\pdfoutput=1
\documentclass[11pt,a4paper]{article}
\usepackage[T1]{fontenc}
\usepackage{lmodern}
\usepackage{microtype}
\usepackage[margin=2.5cm]{geometry}
\usepackage{amsmath,amssymb,amsthm}
\usepackage{thmtools}
\usepackage{xcolor}
\usepackage[colorlinks=true,linkcolor=blue!50!black,citecolor=blue!50!black,urlcolor=blue!50!black]{hyperref}
\usepackage[capitalise,nameinlink,noabbrev]{cleveref}
\hypersetup{pdftitle={Polynomial Equivalence of DRAT and Deletion Substitution Redundancy Without New Variables}, pdfauthor={Shu Chi}}

\declaretheorem[name=Theorem,numberwithin=section]{theorem}
\declaretheorem[name=Lemma,sibling=theorem]{lemma}
\declaretheorem[name=Corollary,sibling=theorem]{corollary}
\declaretheorem[name=Proposition,sibling=theorem]{proposition}
\declaretheorem[name=Definition,sibling=theorem,style=definition]{definition}
\declaretheorem[name=Example,sibling=theorem,style=definition]{example}
\declaretheorem[name=Remark,sibling=theorem,style=remark]{remark}
\numberwithin{equation}{section}

\newcommand{\vars}{\operatorname{vars}}

\title{Polynomial Equivalence of DRAT and Deletion Substitution Redundancy Without New Variables}
\author{Shu Chi\\[2pt]\small ORCID \href{https://orcid.org/0009-0008-9021-9597}{0009-0008-9021-9597}}
\date{December 2026}

\begin{document}

\maketitle

\begin{abstract}
Clausal proof systems without new variables capture what SAT solvers can
certify on the input alphabet. Buss and Thapen (2021) showed that, with clause
deletion, $\mathrm{DRAT}^-$, $\mathrm{DSPR}^-$ and $\mathrm{DPR}^-$ are
polynomially equivalent, and singled out the relative strength of
$\mathrm{DPR}^-$ and deletion substitution redundancy ($\mathrm{DSR}^-$) as an
open question. We prove that $\mathrm{DSR}^-$ is not stronger: deletion blocked-clause
proofs without new variables ($\mathrm{DBC}^-$) polynomially simulate
$\mathrm{DSR}^-$, also in the more general form of substitution redundancy
checked by current SR proof checkers, so all these systems are polynomially
equivalent. A substitution
step for a clause $C$ is simulated in place: after one Davis--Putnam
elimination, a variable of $C$ acts as a switch, the substituted clauses are
renamed on the branch where $C$ is false, and the database is restored exactly.
With deletion, a constant number of fresh variables adds no power either. We
further show that $\mathrm{DBC}^-$ is polynomially equivalent to Kullmann's
generalized extended resolution with deletion whose extension variables reuse
input variables not in use. Hence $\mathrm{DRAT}^-$ simulates extended
resolution if and only if extension variables can always be recycled into
$n+O(1)$ names; Cook's refutation of the pigeonhole principle admits such a
schedule. On sparse bounded-width formulas, $\mathrm{DBC}^-$ simulates
bounded-width extended resolution with linearly many live extension variables,
and streaming systems such as tree-like $\mathrm{Res}(\mathrm{MOD}_p)_k$,
constant-degree cutting planes and constant-width ordered decision diagrams,
which gives polynomial-size refutations of bounded-width linear systems modulo
$p$ and of graph pigeonhole formulas of bounded pigeon degree. The main results
are formally verified in Lean~4.
\end{abstract}

\medskip
\noindent\textbf{Keywords.} proof complexity, DRAT, propagation redundancy, substitution redundancy, blocked clauses, clause deletion, extended resolution, formal verification.

\smallskip
\noindent\textbf{Formal verification.} The Lean~4 formalization of the main results
(about 28\,000 lines) is included as ancillary files of this arXiv submission.

% ==============================================================================
\section{Introduction}\label{sec:intro}

Modern SAT solvers certify unsatisfiability by clausal proofs in redundancy
systems such as $\mathrm{DRAT}$, whose steps preserve satisfiability rather
than logical implication~\cite{jbh,whh,hkb-cade}. With unrestricted fresh
variables, blocked-clause addition ($\mathrm{BC}$) already polynomially
simulates extended resolution ($\mathrm{ER}$)~\cite{kullmann}, and
$\mathrm{DRAT}$ is polynomially equivalent to $\mathrm{ER}$~\cite{krh}. To
isolate the power of redundancy on the input alphabet itself, Heule, Kiesl and
Biere~\cite{hkb-cade}, Kiesl, Rebola-Pardo and Heule~\cite{krh}, and Buss and
Thapen~\cite{bt} studied systems that may not introduce new variables, marked
by a superscript minus. A propagation-redundancy ($\mathrm{PR}$) step is
justified by a partial assignment~\cite{hkb-cade}; a substitution-redundancy
($\mathrm{SR}$) step, introduced by Buss and Thapen~\cite{bt}, by a
substitution that may permute, negate, identify and fix variables. Such steps
express symmetry breaking succinctly, and they give short refutations of
pigeonhole and parity formulas without new variables~\cite{hkb-cade,bt}.

Without clause deletion these restrictions matter: several of the resulting
systems are separated exponentially~\cite{bt,yolcu,yol24}. With unrestricted
deletion, marked by the prefix $\mathrm{D}$, the lower tiers collapse:
$\mathrm{DBC}^-\equiv_p\mathrm{DRAT}^-\equiv_p\mathrm{DSPR}^-\equiv_p
\mathrm{DPR}^-$~\cite{krh,bt}, while for substitution redundancy only
$\mathrm{DPR}^-\le_p\mathrm{DSR}^-$ was known. Buss and
Thapen~\cite[Section~6]{bt} single out the relative strength of
$\mathrm{DPR}^-$, $\mathrm{DSR}^-$ and related systems as a particularly
important open question, and ask whether $\mathrm{DPR}^-$ or $\mathrm{DSR}^-$
simulates $\mathrm{ER}$.

\subsection{Main results}

For $e\ge 0$ write $\mathrm{DBC}_e$, $\mathrm{DRAT}_e$, $\mathrm{DSPR}_e$,
$\mathrm{DPR}_e$ and $\mathrm{DSR}_e$ for the deletion-enabled systems in which
every active database, together with a proposed addition, mentions at most $e$
variables outside the input alphabet (\cref{sec:prelim}); $e=0$ gives the
systems without new variables. Guarded $\mathrm{SR}$ requires
$\Gamma\vdash_1 C\vee\sigma Q$ for every $Q\in\Gamma\cup\{C\}$. It contains
the $\mathrm{SR}$ of Buss and Thapen, it is the form of $\mathrm{SR}$ used by
Gocht and Nordström~\cite{gn21} and checked by the verified $\mathrm{SR}$
checker of Codel, Avigad and Heule~\cite{cah24}, and it is the weak
substitution redundancy ($\mathrm{WSR}$) of Rebola-Pardo~\cite{rp23} without
its simultaneous deletion of premises.

\begin{theorem}[Collapse of the deletion-enabled hierarchy]\label{thm:main-collapse}
For every $e\ge 0$, the systems $\mathrm{DBC}_e$, $\mathrm{DRAT}_e$,
$\mathrm{DSPR}_e$, $\mathrm{DPR}_e$, $\mathrm{DSR}_e$ and guarded
$\mathrm{DSR}_e$ are polynomially equivalent. Precisely, let $F_0$ be a CNF on
$n_0$ variables. An $S$-step refutation of $F_0$ in any of these systems whose
active databases have at most $s$ clauses translates in deterministic
polynomial time into a refutation of $F_0$ in any other of them
\begin{enumerate}
\item with the same budget $e$, at most $100\,S\,(n_0+e+1)\,(s+1)^2$ steps and
clause space at most $s+100\,(n_0+e+1)(s+1)^2$, and
\item with budget $e+1$, at most $100\,S\,(n_0+e+1)\,(s+2)$ steps and clause
space at most $s+100\,(n_0+e+1)(s+2)$, and
\item with the same budget $e$, at most
$43\,S\,(n_0+e+1)\bigl(s+2+\tfrac14(z/n_0+4)^2\bigr)$ steps, if the active
databases have at most $z$ literal occurrences.
\end{enumerate}
In particular $\mathrm{DBC}^-$, $\mathrm{DRAT}^-$, $\mathrm{DSPR}^-$,
$\mathrm{DPR}^-$, $\mathrm{DSR}^-$ and guarded $\mathrm{DSR}^-$ are
polynomially equivalent, and, as $s\le|F_0|+S$, the step count in~(1) is
$O(S\,n_0\,(|F_0|+S)^2)$.
\end{theorem}

For $e=0$, the polynomial equivalence of $\mathrm{DBC}^-$, $\mathrm{DRAT}^-$,
$\mathrm{DSPR}^-$ and $\mathrm{DPR}^-$ was known~\cite{krh,bt}; what is new is
that $\mathrm{DSR}^-$ and guarded $\mathrm{DSR}^-$ belong to the same class.
Thus $\mathrm{DSR}^-$ is no stronger than $\mathrm{DPR}^-$: without new
variables, the deletion-enabled redundancy systems form a single
polynomial-simulation class. Previously known eliminations of substitution
steps introduce fresh variables for every step~\cite{bt}.
Part~(2) is the analogue for substitution redundancy of the translation of
$\mathrm{PR}$ proofs into $\mathrm{DRAT}$ proofs with one new variable by Heule
and Biere~\cite{hb18}; part~(1) replaces the new variable by one Davis--Putnam
elimination per step, and part~(3) eliminates a rarely occurring variable: for
a refutation of width $w$ we have $z\le ws$, so the overhead is $O(S\,n_0\,s)$
steps whenever $s\le(n_0/w)^2$. The collapse extends to $\mathrm{WSR}$ with
simultaneous deletion (\cref{prop:wsr-sbc}). The simulation deletes input
clauses temporarily, and some deletion of input clauses is unavoidable:
$\mathrm{DRAT}^-$ refutations of the bit-pigeonhole principle that never delete
an input clause have exponential size, whereas $\mathrm{SPR}^-$ refutes it in
polynomial size~\cite[Theorems~4.4 and~5.4]{bt}.

\paragraph*{Fresh variables and names.}
By \cref{thm:main-collapse}, $\mathrm{DSR}^-$ simulates $\mathrm{ER}$ or Frege
if and only if $\mathrm{DBC}^-$ does, and superpolynomial lower bounds for
$\mathrm{DBC}^-$ transfer to $\mathrm{DSR}^-$. With deletion, a constant number
of fresh variables adds no power (\cref{thm:elim-fresh,cor:const-budget}): the
simulation keeps the Davis--Putnam elimination of a fresh variable instead of
the database. What separates $\mathrm{DBC}^-$ from $\mathrm{ER}$ is therefore
not the use of new variables but the number of names in use. We show that
$\mathrm{DBC}^-$ is polynomially equivalent to generalized extended resolution
with deletion in the sense of Kullmann~\cite{kullmann} whose extension
variables are input variables not currently in use, and that it simulates
every refutation by generalized extended resolution with deletion, over any
alphabet, that never has more than $n+O(1)$ variables in use
(\cref{thm:ext-no-new,thm:live-names}). Consequently:

\begin{corollary}\label{cor:er-iff}
$\mathrm{DRAT}^-$, equivalently $\mathrm{DSR}^-$, polynomially simulates
$\mathrm{ER}$ if and only if a polynomial-time algorithm converts every
$\mathrm{ER}$ refutation of a CNF on $n$ variables into a refutation by
generalized extended resolution with deletion that has at most $n+O(1)$
variables in use at every step.
\end{corollary}

Such conversions exist for extended resolution refutations with
logarithmically many live extension variables (\cref{thm:few-ext}) and for
Cook's refutation of the pigeonhole principle~\cite{coo76}, scheduled column by
column (\cref{ex:cook}). Moreover, $\mathrm{DBC}^-$ is closed under
restrictions after which at most a constant number of variables disappear
(\cref{thm:restrict}), whereas closure under all restrictions, even those that
assign a single variable, is equivalent to simulating $\mathrm{ER}$, by the
padding argument of Buss and Thapen~\cite[Theorem~2.4]{bt}.

\paragraph*{Sparse formulas.}
On sparse formulas, $\mathrm{DBC}^-$ simulates much stronger systems. On every
unsatisfiable $w$-CNF with $O(n)$ clauses, it simulates width-$O(\log n)$
deletion extended resolution that keeps up to $\varepsilon_0n-2$ extension
variables live, and Frege refutations with as many live non-atomic
subformulas (\cref{thm:main-skolem}). It also simulates, in logarithmic
configuration space or tree-like, every line-based system whose lines are read
along a fixed variable order by a bounded number of small automata
(\cref{thm:main-stream,cor:tree-stream}). This covers
$\mathrm{Res}(\mathrm{MOD}_p)_k$, cutting planes of constant degree and ordered
decision diagrams of constant width, and gives polynomial-size
$\mathrm{DBC}^-$ refutations of bounded-width linear systems modulo $p$, of
perfect matching formulas of bounded degree, and of graph pigeonhole formulas
in which every pigeon has bounded degree, with no condition on the holes
(\cref{cor:counting}). Buss and Thapen~\cite[Section~6]{bt} mention 3-XOR
systems, even colouring and graph pigeonhole formulas as possible hard examples
for the systems without new variables; with deletion, none of them is hard on
instances of bounded degree. A formula family that separates $\mathrm{ER}$ from
$\mathrm{DSR}^-$ must defeat all of these simulations.

\paragraph*{Formal verification.}
All theorems of \cref{sec:prelim,sec:main-sim,sec:fresh,sec:sparse}, with their
explicit bounds, are formally verified in Lean~4 with Mathlib
(\cref{sec:lean}). The development has about 28\,000 lines and no
\texttt{sorry}, and its 106 audited results use only the standard axioms. It
defines unit propagation both inductively and operationally and proves the two
definitions equivalent, so the trusted base consists of short definitions.

\subsection{Techniques}

A $\mathrm{PR}$ witness assigns constants and satisfies the new clause $C$
through a single literal, which serves as a RAT pivot for adjusting one
variable at a time~\cite{krh,bt}. A substitution can instead permute, negate
and merge variables, and may satisfy $C$ only jointly, as $\sigma(x_1)=y$,
$\sigma(x_2)=\neg y$ does for $C=x_1\vee x_2$. Applying such a map in place
seems impossible while every variable is occupied by clauses of the database.

The first observation is that the checks $\Gamma\vdash_1 C\vee\sigma Q$ are made
under the assignment falsifying $C$, so the witness may be assumed to map no
variable to a variable of $C$ (\cref{lem:basic-props}): on the branch where $C$
is false, the variables of $C$ are free. Given a fresh variable $g$, install
$g\leftrightarrow C$ by blocked clauses and split the database into the
branches $\{\neg g\vee Q\}$ and $\{g\vee\sigma Q\}$. Blocking checks on the
$+g$ branch ignore the $-g$ branch, so the substituted clauses can be renamed in
place, one variable at a time, until $\sigma$ is inverted; then every $Q$
follows from the two branches (\cref{lem:branch-invert}).

Without a fresh variable, a variable $u$ of $C$ is the switch. After a
Davis--Putnam elimination of $u$ from $\Gamma\cup\{C\}$, every clause
$\neg u\vee Q'$ for a resolvent $Q'$ is a weakening of a clause of $\Gamma$, the
clauses $u\vee\sigma Q'$ follow from the checks, and the branch argument yields
the eliminated database, from which the clauses containing $u$ are restored by
blocked-clause and RAT steps. Choosing a rarely occurring switch keeps the
elimination cheap (\cref{thm:step-sim}).

Fresh variables are removed in the same spirit: a $\mathrm{DBC}_{e+1}$
derivation is replayed on the Davis--Putnam elimination of its extra variable.
For $\mathrm{DGER}^-$, a clause $C$ blocked on $\ell$ is simulated as by Kiesl,
Rebola-Pardo and Heule~\cite{krh}: a name $f$ not in use is defined as
$\ell\vee\neg(C\setminus\{\ell\})$, the variable of $\ell$ is renamed to $f$,
and the old name becomes free. A first free name is obtained by eliminating an
input variable. The sparse simulations eliminate a large set of low-degree
variables at once and reuse their names through bounded-scope Skolem
substitution (\cref{sec:sparse}).

\subsection{Related work}
Buss and Thapen~\cite{bt} introduced $\mathrm{SR}$, proved
$\mathrm{DRAT}^-\equiv_p\mathrm{DSPR}^-\equiv_p\mathrm{DPR}^-$, with
$\mathrm{DBC}^-\equiv_p\mathrm{DRAT}^-$ from~\cite{krh}, and gave
polynomial-size $\mathrm{SPR}^-$ refutations of the pigeonhole, bit-pigeonhole
and parity principles and of Tseitin formulas on any
graph~\cite[Section~4]{bt}; the published proof for the clique--colouring
principle contains a mistake, corrected in~\cite{btcorr}. Their simulation of $\mathrm{DPR}^-$ frees one input
variable per step by Davis--Putnam elimination and uses it as the single extra
variable of Heule and Biere~\cite{hb18}; our proofs of
\cref{thm:step-sim}(1) and \cref{thm:elim-fresh} use the same device, applied to
substitutions and kept across many steps. Eliminating a variable to reuse its
name also appears in the $\mathrm{DRAT}^-$ proofs of parity formulas of Chew and
Heule~\cite{chew}, and reusing the names of eliminated variables is harmless in
these systems~\cite[Section~1.4]{bt}. Kiesl, Rebola-Pardo and Heule~\cite{krh}
simulate $\mathrm{DRAT}$ in $\mathrm{ER}$ by defining a new variable for each
RAT step and renaming; \cref{thm:ext-no-new} recycles these names among the
input variables. Buss and Thapen~\cite[Lemma~2.2 and Theorem~2.4]{bt} showed
that $\mathrm{BC}^-$ simulates $\mathrm{ER}$ on formulas padded with one dummy
variable per extension variable, and that a system that simulates
$\mathrm{BC}^-$ and is closed under restrictions simulates $\mathrm{ER}$;
\cref{cor:er-iff} replaces the padding by a budget of $n+O(1)$ names on the
original formula. Translations of Gaussian elimination into $\mathrm{DRAT}$ use
new variables~\cite{pr16}.

Rebola-Pardo~\cite{rp23} introduced weak substitution redundancy and gave
shorter proofs without new variables. Without deletion, Yolcu and
Heule~\cite{yolcu} and Yolcu~\cite{yol24} proved exponential separations and
lower bounds for set-blocked clauses, and generalized extended resolution
without new variables and with only temporary deletion needs exponential size
for the pigeonhole principle~\cite{kullmann,yolcu}; with arbitrary deletion,
the corresponding system $\mathrm{DGER}^-$ is as strong as $\mathrm{DBC}^-$
(\cref{thm:ext-no-new}).
Bonacina, Bonet, Kolokolova and Lauria~\cite{bbkl26} gave set-blocked
refutations without new variables and without deletion of perfect matching
formulas on odd grids, the mutilated chessboard and related principles. Yolcu
and Heule~\cite[Question~1.8]{yolcu} ask whether $\mathrm{DBC}^-$ simulates a
subsystem of Frege stronger than resolution; on sparse formulas,
\cref{cor:tree-stream} gives simulations of systems that resolution does not
simulate, such as tree-like $\mathrm{Res}(\mathrm{MOD}_2)_1$, which refutes
bounded-degree Tseitin formulas in polynomial size. The soundness of
RAT, PR and SR steps has been formally verified in ACL2, Coq, Isabelle, HOL4
and Lean~\cite{cfhhks17,lam20,thm21,cah24}, and a recent Lean library
formalizes blocked, set-blocked and generalized extension rules~\cite{cslib};
we are not aware of earlier formalizations of simulations between redundancy
systems.

\cref{sec:prelim} gives definitions, \cref{sec:main-sim} proves
\cref{thm:main-collapse}, \cref{sec:fresh} treats fresh variables, restrictions
and names, \cref{sec:sparse} states the simulations on sparse formulas, and
\cref{sec:lean} describes the formal verification. Omitted proofs and further
results are in the appendix.

% ==============================================================================
\section{Definitions}\label{sec:prelim}

A literal is a variable $v$ or its negation $\neg v$; we write $v^{+1}=v$,
$v^{-1}=\neg v$, $\neg\neg v=v$, and $\mathrm{Lits}(V)$ for the literals over
$V$. A clause is a finite set of literals, read as their disjunction; it is a
tautology ($\top$) if it contains a complementary pair. The empty clause is
$\bot$. A database is a finite set of nontautological clauses. For a
nontautological clause $C$, $\alpha_C$ is the minimal assignment falsifying
$C$. For an assignment $\alpha$, $\Gamma|_\alpha$ drops the clauses of
$\Gamma$ satisfied by $\alpha$ and removes the falsified literals from the
others.

\emph{Unit propagation} on $\Gamma$ from a partial assignment repeatedly sets
the remaining literal of a unit clause to true, and reaches a \emph{conflict}
when a clause becomes falsified. For a nontautological clause $C$ we write
$\Gamma\vdash_1 C$ if unit propagation on $\Gamma|_{\alpha_C}$ reaches a
conflict, and $\Gamma\vdash_1\top$ always holds; adding $C$ under
$\Gamma\vdash_1 C$ is a \emph{RUP} step. Equivalently, $\Gamma\vdash_1 C$
holds if some clause of $\Gamma$ consists of literals whose negations are
derivable from the literals of $\alpha_C$ by the closure rule ``if all
literals of $D\in\Gamma$ except $\ell$ are false, then $\ell$ is true''; this
equivalence is part of the formal verification.

A \emph{substitution} $\sigma$ maps variables to $\{0,1\}\cup\mathrm{Lits}$,
acts as the identity outside a finite domain, and extends to literals by
$\sigma(\neg v)=\neg\sigma(v)$. For a clause $Q$, $\sigma Q$ is the set
$\{\sigma(\ell):\ell\in Q\}$ with $0$ removed, read as $\top$ if it contains $1$
or a complementary pair.

\begin{definition}[Redundancy rules]\label{def:sr-rules}
Let $C$ be a nonempty nontautological clause and $\Gamma$ a database.
\begin{enumerate}
\item $C$ is $\mathrm{SR}$ w.r.t.\ $\Gamma$ with witness $\sigma$ if
$\sigma C=\top$ and $\Gamma|_{\alpha_C}\vdash_1\sigma Q$ for every
$Q\in\Gamma$. It is $\mathrm{PR}$ if $\sigma$ maps its domain to $\{0,1\}$,
and $\mathrm{SPR}$ if moreover its domain is $\vars(C)$.
\item $C$ is $\mathrm{RAT}$ on $\ell\in C$ if
$\Gamma\vdash_1 C\vee(D\setminus\{\neg\ell\})$ for every $D\in\Gamma$ with
$\neg\ell\in D$, and $\mathrm{BC}$ on $\ell$ if all these clauses are
tautologies.
\item $C$ is \emph{guarded} $\mathrm{SR}$ with witness $\sigma$ if
$\Gamma\vdash_1 C\vee\sigma Q$ for every $Q\in\Gamma\cup\{C\}$, where
$C\vee\top=\top$. This is the weak substitution redundancy of~\cite{rp23}; we
do not need $C\ne\bot$.
\end{enumerate}
\end{definition}

\paragraph*{Proof systems.}
Let $F_0$ be a CNF with alphabet $V_0=\vars(F_0)$, $|V_0|=n_0$. A derivation
in a deletion system is a sequence of databases starting at $F_0$; each step
adds a nontautological clause by RUP, adds a clause by the system's rule, or
deletes any active clause, input clauses included. A refutation ends in a
database containing $\bot$. The \emph{budget} is at most $e$ if at every step
the database together with the proposed clause mentions at most $e$ variables
outside $V_0$; the witnesses of $\mathrm{SR}$, $\mathrm{PR}$ and
$\mathrm{SPR}$ may then only mention $V_0$ and the variables in use. This
defines $\mathrm{DBC}_e,\dots,\mathrm{DSR}_e$ and guarded $\mathrm{DSR}_e$;
the superscript minus denotes $e=0$. The \emph{clause space} is the largest
number of clauses in an active database. A system $P_1$ polynomially
simulates $P_2$ if a polynomial-time algorithm maps every $P_2$-refutation of
any $F_0$ to a $P_1$-refutation of $F_0$~\cite{cr}.
Guarded $\mathrm{SR}$ is the condition $\Gamma\wedge\neg C\vdash_1(\Gamma\wedge
C)|_\sigma$ of~\cite{gn21,cah24}, written clause by clause. The name refers to
the clause $C$ in each check and is unrelated to the guarded extension
variables of Yolcu and Heule~\cite{yolcu}.

\begin{restatable}[Basic properties]{lemma}{basicprops}\label{lem:basic-props}
Let $\Gamma$ be a database and $C$ a nontautological clause.
\begin{enumerate}
\item Every $\mathrm{SR}$ step $(C,\sigma)$ is a guarded $\mathrm{SR}$ step.
\item If $C$ is guarded $\mathrm{SR}$ w.r.t.\ $\Gamma$ and $\beta\models\Gamma$,
then $\beta\models\Gamma\cup\{C\}$ or $\beta\circ\sigma\models\Gamma\cup\{C\}$.
Hence all six systems are sound.
\item Every BC clause is RAT on the same pivot. If $C$ is RAT on $\ell$, then
the assignment $\omega$ that agrees with $\alpha_C$ on $\vars(C)$ except
$\omega(\ell)=1$ witnesses that $C$ is $\mathrm{SPR}$ and that $C$ is guarded
$\mathrm{SR}$.
\item Let $\vars(\Gamma\cup\{C\})\subseteq V$ and let $\sigma_V$ replace, in
the values of $\sigma$ on $V$, every variable outside $V$ by $0$, and be the
identity outside $V$. If $C$ is guarded $\mathrm{SR}$ with $\sigma$, it is
guarded $\mathrm{SR}$ with $\sigma_V$.
\item Let $\sigma^C$ replace, in the values of $\sigma$, every literal of $C$
by $0$ and every literal whose negation is in $C$ by $1$. If $C$ is guarded
$\mathrm{SR}$ with $\sigma$, it is guarded $\mathrm{SR}$ with $\sigma^C$.
\end{enumerate}
By~(4) and~(5), a witness for $C$ over $V$ may be assumed normalized:
$\sigma(v)\in\{0,1\}\cup\mathrm{Lits}(V\setminus\vars(C))$ for every $v\in V$.
\end{restatable}

The following lemma expands one RAT step into BC, RUP and deletion steps
without new variables and restores the database exactly.

\begin{restatable}[RAT via BC]{lemma}{ratindbc}\label{lem:rat-in-dbc}
Let $\Gamma$ be a database over $V$ ($|V|=n$) and $C$ a clause over $V$ that is
RAT on $\ell$ w.r.t.\ $\Gamma$. Call $D\in\Gamma$ \emph{bad} if $\neg\ell\in D$
and $C\vee B_D\ne\top$, where $B_D=D\setminus\{\neg\ell\}$. If $b$ clauses are
bad, then at most $(2n+8)\,b+1$ BC, RUP and deletion steps over $V$ transform
$\Gamma$ into $\Gamma\cup\{C\}$.
\end{restatable}

\noindent The proofs of \cref{lem:basic-props,lem:rat-in-dbc} are in
\cref{app:prelim}.

% ==============================================================================
\section{Simulating guarded DSR without new variables}\label{sec:main-sim}

We first invert a substitution on one branch of a split database and then
simulate a single step; omitted proofs are in \cref{app:main-sim}.

Fix a variable $g$. A clause \emph{on the $+g$ branch} has the form $g\vee E$
with $g\notin\vars(E)$. If every clause of $N$ contains $\neg g$, then any
resolvent of $g\vee E$ with a clause of $N$ on a pivot other than $\pm g$
contains $g$ and $\neg g$; hence blocking checks for $+g$ clauses on such
pivots only see the $+g$ branch.
The basic operation relocates one variable of the $+g$ branch. If the bodies of
the $+g$ clauses avoid a variable $t$, the clauses $g\vee\neg t\vee s$ and
$g\vee t\vee\neg s$ are blocked on $\neg t$ and $t$, and with them every body
$E$ can be rewritten to $E[s\mapsto t]$ by RUP, after which the old clauses are
deleted (\cref{lem:branch-routing}).

\begin{restatable}[Inverting a substitution on a branch]{lemma}{branchinvert}\label{lem:branch-invert}
Let $Y$ be a set of variables, $g\notin Y$, $\mathcal F$ a set of
nontautological clauses over $Y$, and $\sigma$ a map from $Y$ to
$\{0,1\}\cup\mathrm{Lits}(Y)$ such that some variable of $Y$ is the variable of
no value of $\sigma$. Then at most $(4|Y|+5)(|\mathcal F|+3)$ BC, RUP and
deletion steps over $Y\cup\{g\}$ transform
\[
  \{\neg g\vee Q:Q\in\mathcal F\}\cup\{g\vee\sigma Q:Q\in\mathcal F,\ \sigma Q\ne\top\}
\]
into $\mathcal F$.
\end{restatable}

\begin{proof}[Proof idea]
The values of $\sigma$ partition the variables into fibers
$\{y:\sigma(y)\in\{u,\neg u\}\}$. Choose a representative in each nonempty
fiber, and route the $+g$ branch so that every variable $u$ of a value of
$\sigma$ is moved onto the representative of its fiber; a free variable exists
because some variable is not the variable of a value. Then the other variables
are tied to their representatives, or fixed to constants, by blocked clauses on
the $+g$ branch. Under $g=0$ and the assignment falsifying $Q$, the ties
falsify the renamed copy of $\sigma Q$, so $g\vee Q$ is RUP, and $Q$ is its
resolvent with $\neg g\vee Q$.
\end{proof}

\begin{restatable}[Step simulation]{theorem}{stepsim}\label{thm:step-sim}
Let $\Gamma$ be a database over $V$, $|V|=n$, and let $C$ be a nontautological
clause over $V$ that is guarded $\mathrm{SR}$ w.r.t.\ $\Gamma$ with an
arbitrary witness $\sigma$.
\begin{enumerate}
\item At most $100(n+1)(|\Gamma|+1)^2$ BC, RUP and deletion steps over $V$
transform $\Gamma$ into $\Gamma\cup\{C\}$.
\item For every variable $g\notin V$, at most $100(n+1)(|\Gamma|+2)$ BC, RUP
and deletion steps over $V\cup\{g\}$ transform $\Gamma$ into $\Gamma\cup\{C\}$.
\item For every variable $x\in V$, at most
$43(n+1)\bigl(|\Gamma|+2+(p+2)(q+2)\bigr)$ BC, RUP and deletion steps over $V$
transform $\Gamma$ into $\Gamma\cup\{C\}$, where $p$ and $q$ clauses of
$\Gamma$ contain $x$ and $\neg x$. Hence at most
$43(n+1)\bigl(|\Gamma|+2+\tfrac14(\|\Gamma\|/n+4)^2\bigr)$ such steps suffice
for $n\ge1$, where $\|\Gamma\|$ is the number of literal occurrences in
$\Gamma$.
\end{enumerate}
The steps are constructible in polynomial time.
\end{restatable}

\begin{proof}[Proof of \cref{thm:step-sim}(2)]
If $C=\bot$, the check for $Q=C$ is $\Gamma\vdash_1\bot$. Let $C\ne\bot$, and
let $\sigma$ be normalized (Lemma~\ref{lem:basic-props}). Then, for every
clause $Q$ over $V$ with $\sigma Q\ne\top$, the clause $\sigma Q$ avoids
$\vars(C)$ and $C\vee\sigma Q\ne\top$.

Put $\mathcal F=\Gamma\cup\{C\}$. Add $C\vee\sigma Q$ for $Q\in\mathcal F$
with $\sigma Q\ne\top$ (guarded condition). Add $\neg g\vee C$ by BC on
$\neg g$ and $g\vee\neg\ell$ for $\ell\in C$ by BC on $g$. Add $\neg g\vee Q$
for $Q\in\Gamma$ and $g\vee\sigma Q$ for $Q\in\mathcal F$ by RUP: under $g=0$
the binary clauses falsify $C$, which falsifies $C\vee\sigma Q$. Delete
everything outside the two branches of Lemma~\ref{lem:branch-invert} for $Y=V$
and $\mathcal F$. Its hypothesis holds because no variable of $C$ is the
variable of a value of $\sigma$, and it yields $\Gamma\cup\{C\}$.
\end{proof}

\begin{proof}[Proof sketch of \cref{thm:step-sim}(1) and~(3)]
Flipping the sign of a variable maps all steps to steps of the same kind, so we
may assume that $C=u\vee C_0$ with $u$ positive and $C_0\ne\bot$ (a unit clause
$C$ is the resolvent of the guarded $\mathrm{SR}$ clauses $C\vee x$ and
$C\vee\neg x$, which have the same witness). Let $\mathcal F'$ be the
Davis--Putnam elimination of $u$ from $\Gamma\cup\{C\}$; its clauses that are
not resolvents of $\Gamma$ contain $C_0$. First add the clauses $C\vee\sigma Q'$
for $Q'\in\mathcal F'$, which follow from the guarded checks by
\cref{lem:subst-res}, together with the resolvents of $\Gamma$ and the
weakenings $\neg u\vee Q'$ of the clauses $Q'\supseteq C_0$, and delete the
rest. Now every clause containing $\neg u$ contains $C_0$, so the clauses
$u\vee\neg m$, $m\in C_0$, are blocked on $u$; with them, the clauses
$u\vee\sigma Q'$ and $\neg u\vee Q'$ are RUP, and the database is split into
two branches with switch $u$. \Cref{lem:branch-invert}, with a variable of
$C_0$ as the free variable, turns it into $\mathcal F'$, from which the clauses
of $\Gamma\cup\{C\}$ containing $u$ are restored by blocked-clause and RAT
steps (\cref{lem:rat-in-dbc}). The elimination produces at most
$|\Gamma|+1+pq$ clauses if $p$ and $q$ clauses contain $u$ and $\neg u$, which
gives~(1); for~(3) the switch is chosen with few occurrences, using
$C\vee x$ and $C\vee\neg x$ when $x\notin\vars(C)$.
\end{proof}

\begin{proof}[Proof of Theorem~\ref{thm:main-collapse}]
By Lemma~\ref{lem:basic-props}(1),(3) each of the six rules implies guarded
$\mathrm{SR}$ (with a witness over the variables in use), and every BC clause
is an instance of each rule. It therefore suffices to translate guarded
$\mathrm{DSR}_e$ into $\mathrm{DBC}_e$ and into $\mathrm{DBC}_{e+1}$. RUP and
deletion steps are kept. A guarded $\mathrm{SR}$ addition of $C_t$ to
$\Gamma_t$ is replaced by Theorem~\ref{thm:step-sim} over
$V_t=V_0\cup\vars(\Gamma_t\cup\{C_t\})$, where $|V_t|\le n_0+e$. In~(1) all
intermediate clauses lie over $V_t$, so the budget $e$ is respected, and the
step costs at most $100(n_0+e+1)(|\Gamma_t|+1)^2\le 100(n_0+e+1)(s+1)^2$ steps.
In~(2) they lie over $V_t\cup\{g\}$ for a variable $g\notin V_t$ that is absent
again at the end, so the budget $e+1$ is respected, and the step costs at most
$100(n_0+e+1)(s+2)$ steps. Part~(3) uses Theorem~\ref{thm:step-sim}(3) in the
same way, with $\|\Gamma_t\|/|V_t|\le z/n_0$. Each replacement starts from
$\Gamma_t$, so its databases have at most $s$ plus that many clauses. All constructions are
explicit and polynomial in the size of the input proof.
\end{proof}

\begin{restatable}[WSR and set-blocked clauses]{proposition}{wsrsbc}\label{prop:wsr-sbc}
Let $\Gamma$ be a database over $V$, $|V|=n$, and $C$ a nontautological clause
over $V$.
\begin{enumerate}
\item If $C$ is set-blocked~\cite{kstb16,yolcu} w.r.t.\ $\Gamma$ on a nonempty
$L\subseteq C$, that is, $(C\setminus L)\cup(D\setminus\overline L)=\top$ for
every $D\in\Gamma$ that meets $\overline L=\{\neg\ell:\ell\in L\}$ and misses
$L$, then $C$ is $\mathrm{SPR}$ w.r.t.\ $\Gamma$.
\item If $\Delta\subseteq\Gamma$ and $\Gamma\vdash_1 C\vee\sigma Q$ for every
$Q\in(\Gamma\setminus\Delta)\cup\{C\}$, the condition of a $\mathrm{WSR}$ step
modulo $\Delta$~\cite[Definition~7]{rp23}, then at most
$500(n+1)(|\Gamma|+1)^2$ BC, RUP and deletion steps over $V$ transform $\Gamma$
into $(\Gamma\setminus\Delta)\cup\{C\}$, and so do at most
$300(n+1)(|\Gamma|+2)$ such steps over $V\cup\{g\}$ for every variable
$g\notin V$.
\end{enumerate}
Hence parts~(1) and~(2) of Theorem~\ref{thm:main-collapse} extend, at every
budget $e$, to set-blocked clauses with deletion, and to $\mathrm{WSR}$ proofs with
$500$ and $300$ in place of $100$.
\end{restatable}

\noindent Part~(1) is due to Heule, Kiesl and Biere~\cite{hkb-cade}; it is
included because the formalization covers it. In~\cite[Definition~7]{rp23} a
clause $Q$ may also pass the check because $\sigma$ trivializes it or because
$\neg C\models Q|_\sigma$; in both cases $C\vee\sigma Q$ is a tautology, so
part~(2) covers every $\mathrm{WSR}$ step. The proof of part~(2) and further
special cases are in \cref{app:main-sim}.

% ==============================================================================
\section{Fresh variables, restrictions and names}\label{sec:fresh}

With deletion, a constant number of fresh variables does not add power. The
simulation keeps, instead of the database, its Davis--Putnam elimination at a
fresh variable.
Buss and Thapen~\cite[Section~3.1]{bt} use this device for a single step of
their simulation of $\mathrm{DPR}^-$; here it is maintained through the whole
derivation. Omitted proofs are in \cref{app:fresh}.

\begin{restatable}[Eliminating a fresh variable]{theorem}{elimfresh}\label{thm:elim-fresh}
Let $F_0$ be a CNF on $n_0$ variables and $e\ge0$. An $S$-step
$\mathrm{DBC}_{e+1}$ refutation of $F_0$ whose active databases have at most $s$
clauses translates in polynomial time into a $\mathrm{DBC}_e$ refutation of
$F_0$ with at most $S(2n_0+2e+9)(s+2)^3$ steps.
\end{restatable}

\begin{proof}[Proof idea]
After each step $t$ of the source, the target database is
$\mathrm{DP}_z(\Gamma_t)$ for the current extra variable $z$. A RUP clause stays
RUP, since a propagation through $z$ is replaced by a propagation through the
resolvent, and a clause blocked on a literal not over $z$ stays blocked. A
clause containing a literal over $z$ is replaced by its resolvents, which are
RUP, tautologies or RAT, and the RAT steps are expanded by
\cref{lem:rat-in-dbc}. As $|\mathrm{DP}_z(\Gamma_t)|\le s+s^2$, each step costs
$O((n_0+e)s^3)$ steps.
\end{proof}

\begin{corollary}[Constant budgets]\label{cor:const-budget}
For every constant $e$, the systems $\mathrm{DBC}_e$, $\mathrm{DRAT}_e$,
$\mathrm{DSPR}_e$, $\mathrm{DPR}_e$, $\mathrm{DSR}_e$ and guarded
$\mathrm{DSR}_e$ are polynomially equivalent to $\mathrm{DBC}^-$.
\end{corollary}

\begin{proof}
Theorem~\ref{thm:main-collapse} gives a $\mathrm{DBC}_e$ refutation, and $e$
applications of Theorem~\ref{thm:elim-fresh}, with clause space at most the
initial size plus the length, give a $\mathrm{DBC}^-$ refutation. The degree of
the polynomial grows exponentially with $e$.
\end{proof}

Buss and Thapen~\cite[Theorem~2.4]{bt} show that a system that simulates
$\mathrm{BC}^-$ and is closed under restrictions simulates $\mathrm{ER}$; their
restriction sets one variable but removes many. With deletion,
$\mathrm{DBC}^-$ simulates $\mathrm{ER}$ if and only if a polynomial-time
algorithm maps every $\mathrm{DBC}^-$ refutation of a CNF $H$ and every literal
$\ell$ to one of $H|_\ell$ (\cref{rem:restrictions-er}). Restrictions that
remove few variables are harmless; here we count every variable that
disappears, not only the assigned one.

\begin{restatable}[Restrictions that remove few variables]{theorem}{restrict}\label{thm:restrict}
Let $H$ be a CNF and $\ell$ a literal such that at most $c$ variables of $H$ do
not occur in $H|_\ell$. For fixed $c$, a $\mathrm{DBC}^-$ refutation of $H$
translates in polynomial time into a $\mathrm{DBC}^-$ refutation of $H|_\ell$.
\end{restatable}

\begin{proof}[Proof idea]
Relative to the variables of $H|_\ell$, the other variables of $H$ are fresh,
$H$ is reached from $H|_\ell$ in $\mathrm{DBC}_c$, and \cref{thm:elim-fresh} is
applied $c$ times.
\end{proof}

\subsection{Live names}

Assigning variables frees their names. Restricting a derivation of an original
clause $D$ by an assignment $\rho$ that falsifies $D$ gives a refutation of the
restricted formula, in which the extension variables can take the names of the
variables of $\rho$; the clause $\neg\rho$ is then learned with one guard
variable (\cref{lem:learn}), which \cref{thm:elim-fresh} removes, and the learned
clauses are merged by resolution.

\begin{restatable}[Few live extension variables]{theorem}{fewext}\label{thm:few-ext}
Let $F$ be a CNF over $X$, $|X|=n$, and let an extended resolution derivation
with deletion, from $A\subseteq F$, of an original clause $D$ of width $w$ have
$S$ steps and at most $k\le n$ simultaneously live extension variables. Then a
$\mathrm{DBC}^-$ derivation from $F$ to $F\cup\{D\}$ has at most
$2^{\max(0,k-w)}\operatorname{poly}(n+|F|+S)$ steps. In particular,
$\mathrm{DBC}^-$ polynomially simulates extended resolution refutations with
$O(\log(n+|F|+S))$ simultaneously live extension variables, on every CNF.
\end{restatable}

The proof of Theorem~\ref{thm:few-ext} needs only that the restricted derivation
fits into the available names at every step. The \emph{names in use} at a step
of a derivation are the variables of the database together with those of the
clause of the step.

\begin{restatable}[Live names]{theorem}{livenames}\label{thm:live-names}
Let $F$ be a CNF over $X$, $|X|=n$, let $e\ge0$, and let a $\mathrm{DBC}$
derivation over any alphabet, from $A\subseteq F$, of an original clause $D$
have $S$ steps, every blocked clause being blocked on a literal over a variable
outside $X$. Let $T\subseteq X\setminus\vars(D)$.
\begin{enumerate}
\item If, for every assignment $\sigma$ of $T$, every step of the derivation
restricted by $\neg D\cup\sigma$ uses at most $n+e$ names, then a
$\mathrm{DBC}^-$ derivation from $F$ to $F\cup\{D\}$ has at most
$2^{|T|}\operatorname{poly}_e(n+|F|+S)$ steps, for a polynomial whose degree
depends only on $e$.
\item If $D=\bot$ and every step uses at most $n+e$ names, then $F$ has a
$\mathrm{DBC}^-$ refutation with at most $E_e(S)$ steps, where $E_0(S)=S$ and
$E_{e+1}(S)=E_e\bigl(S(2n+2e+9)(|F|+S+2)^3\bigr)$; here clauses may be blocked
on any literal.
\item If $T=X\setminus\vars(D)$, the condition on names can be dropped, and $D$ is
learned with $2^{n-|D|}\operatorname{poly}(n+|F|)$ steps.
\end{enumerate}
\end{restatable}

\begin{proof}[Proof idea]
For~(2), keep a permutation of the names that maps the current database into
$X$ and a set $E$ of $e$ further names; at each step it is changed only on the
new names of the clause, which are sent to unused names. Renaming preserves RUP,
blocking and deletion, and \cref{thm:elim-fresh} removes the names of $E$. For~(1)
and~(3), restrict, rename and learn as above.
\end{proof}

Live names, not live extension variables, therefore measure what these
simulations need. For example, the extended resolution refutation of the
pigeonhole principle due to Cook~\cite{coo76} keeps $\Theta(n)$ extension
variables live, so \cref{thm:few-ext} gives only $2^{\Theta(n)}$; but it can be
scheduled within $n$ names.

\begin{example}[Cook's refutation of the pigeonhole principle]\label{ex:cook}
Cook's refutation of $\mathrm{PHP}^{m+1}_m$, with $n=m(m+1)$ variables
$p_{ij}$, derives $\mathrm{PHP}^m_{m-1}$ for
$q_{ij}\leftrightarrow p_{ij}\vee(p_{im}\wedge p_{m+1,j})$ and repeats.
Processing each level column by column, defining $q_{ij}$ and deleting $p_{ij}$
one position at a time, and eliminating $p_{m+1,m}$ by resolution at the start
of the level, the refutation never has more than $n$ variables in use, and every
blocked clause is blocked on its new variable. By \cref{thm:live-names}(2) with
$e=0$ it becomes a $\mathrm{DBC}^-$ refutation of $\mathrm{PHP}^{m+1}_m$ with at
most $2m(3m^3+5m^2+2m)+|\mathrm{PHP}^{m+1}_m|$ steps (\cref{app:fresh}).
Polynomial-size $\mathrm{DBC}^-$ refutations of the pigeonhole principle were
known~\cite{hkb-cade,bt}, and Kullmann~\cite{kullmann} adapted Cook's
refutation to blocked-clause inferences; the example shows that Cook's
refutation fits the name budget. Lean verifies the schedule, the count of names and the bound.
\end{example}

\subsection{Extension without new variables}

Let $\mathrm{DGER}^-$ be generalized extended resolution~\cite{kullmann} with
deletion over the variables $X$ of the input: besides RUP additions and
deletions, a step may add a set $K$ of clauses, each containing a variable
$y\in X$ that does not occur in the current database, such that every resolvent
on $y$ of two clauses of $K$ is a tautology; $K$ defines $y$. Extension variables
are thus input variables that are not in use. With new variables, generalized
extended resolution is polynomially equivalent to $\mathrm{ER}$~\cite{kullmann,krh}.
It differs from the system $\mathrm{GER}^-$ of~\cite{kullmann,yolcu}, which
deletes input clauses only temporarily and needs exponential size for the
pigeonhole principle.

\begin{restatable}[Extension without new variables]{theorem}{extnonew}\label{thm:ext-no-new}
$\mathrm{DGER}^-$ and $\mathrm{DBC}^-$ are polynomially equivalent. A
$\mathrm{DGER}^-$ refutation is a $\mathrm{DBC}^-$ refutation of the same size.
Conversely, an $S$-step $\mathrm{DBC}^-$ refutation of a CNF with $c$ clauses on
$n\ge1$ variables gives a $\mathrm{DGER}^-$ refutation of size at most
$c^2+c+L(2c^2+2c+2L+2n)$, where $L=S(2n+7)(c+S+2)^3$. A refutation by generalized
extended resolution with deletion over any alphabet with at most $n+e$ variables
in use at every step gives a $\mathrm{DBC}^-$ refutation of length at most
$E_e(\text{size})$ as in Theorem~\ref{thm:live-names}(2).
\end{restatable}

\begin{proof}
A definition of $y$ is added clause by clause; each clause is blocked on its
literal of $y$, since $y$ occurs only in the definition and its resolvents there
are tautologies. For the converse, let $z$ be an input variable. Adding the
resolvents on $z$ by RUP and deleting the clauses with $z$ derives
$\mathrm{DP}_z(F)$, and Theorem~\ref{thm:elim-fresh}, with $z$ as the eliminated
variable, refutes $\mathrm{DP}_z(F)$ without $z$. In this refutation a clause $C$
blocked on $\ell$ is simulated with a name $f$ not in use, initially $z$, as
in~\cite{krh}. Let $x$ be the variable of $\ell$, $D=C\setminus\{\ell\}$, and
$\ell_f$ the literal of $f$ with the sign of $\ell$. Define $f$ by
$\ell_f\vee\neg\ell$, $\ell_f\vee D$ and $\neg\ell_f\vee\ell\vee\neg l$ for
$l\in D$, that is, $\ell_f\leftrightarrow\ell\vee\neg D$. For each clause $E$
containing $x$, derive the clause $E'$ with $x$ replaced by $f$ by RUP: from $E$
and $\ell_f\vee\neg\ell$ if $\ell\in E$, and if $\neg\ell\in E$ from $E$ and
$\neg\ell_f\vee\ell\vee\neg l$, where $l\in D$ and $\neg l\in E$ by blocking.
Delete the clauses containing $x$. The database becomes the image of
$\Gamma\cup\{C\}$ under the exchange of $x$ and $f$, and $x$ is no longer in
use. The last statement follows from Theorem~\ref{thm:live-names}(2), since the
clauses of a definition add no names beyond those of the step.
\end{proof}

\begin{proof}[Proof of \cref{cor:er-iff}]
If $\mathrm{DRAT}^-$ simulates $\mathrm{ER}$, translate an $\mathrm{ER}$
refutation into $\mathrm{DBC}^-$ by \cref{thm:main-collapse} and then into
$\mathrm{DGER}^-$ by \cref{thm:ext-no-new}; it uses only the $n$ input
variables. Conversely, a refutation by generalized extended resolution with
deletion with at most $n+c$ variables in use becomes a $\mathrm{DBC}^-$
refutation of length $E_c(\text{size})$, which is polynomial for constant $c$.
\end{proof}

Renaming extension variables into a pool of names is the idea of the padding
argument of Buss and Thapen~\cite{bt}, and eliminating a variable to reuse its
name appears in~\cite{chew}; \cref{thm:ext-no-new} needs no padding, because
\cref{thm:elim-fresh} frees one name. \Cref{thm:few-ext,thm:live-names},
\cref{cor:overflow} and \cref{ex:cook} give conversions as in
\cref{cor:er-iff}; the first three free names by restrictions, which make input
variables constant.

% ==============================================================================
\section{Simulations on sparse formulas}\label{sec:sparse}

By \cref{thm:main-collapse}, superpolynomial lower bounds for $\mathrm{DSR}^-$
are equivalent to superpolynomial lower bounds for $\mathrm{DBC}^-$. On sparse
formulas, $\mathrm{DBC}^-$ simulates considerably stronger systems. Proofs are
in \cref{sec:skolem,sec:streaming}.

\begin{theorem}[Skolem-projected Davis--Putnam simulation]\label{thm:main-skolem}
Fix an integer $w\ge 2$ and a real $c_1>0$, and put
$d_0=\lfloor 2wc_1\rfloor$, $s_0=\max\{1,d_0(w-1)\}$ and
$\varepsilon_0=\bigl(2(1+d_0(w-1))\bigr)^{-1}$. Let $F$ be an unsatisfiable
$w$-CNF on $n$ variables with $m\le c_1 n$ clauses.
\begin{enumerate}
\item For every integer $W\ge1$, a width-$W$ deletion extended resolution
($\mathrm{DER}$) refutation $\Pi$ of $F$ with $S$ steps and at most
$e\le\varepsilon_0 n-2$ live extension variables translates in time
$\mathrm{poly}(|F|+|\Pi|)\cdot 2^{O_{w,c_1}(W)}$ into a $\mathrm{DBC}^-$
refutation of $F$ with at most
\[
  \tfrac14 nd_0^2+m+3+S\cdot 2^{(W+1)(s_0+1)+2}
\]
steps, all of width at most $\max\{2w-2,(W+1)s_0+2\}$, that deletes input
clauses only in one initial batch. In particular, $\mathrm{DBC}^-$
polynomially simulates such refutations of width $W=O(\log(S+n))$. If $\Pi$
deletes learned clauses in $d_{\mathrm{del}}$ batches and
$e+d_{\mathrm{del}}+3\le\varepsilon_0 n$, there is also a $\mathrm{DRAT}^-$
(and $\mathrm{DSPR}^-$) refutation with at most
$\tfrac14 nd_0^2+m+5d_{\mathrm{del}}+6+S\cdot 2^{(W+1)(s_0+1)+3}$ steps of
width at most $\max\{2w-2,(W+1)s_0+5\}$ whose only deletions are the initial
batch of input deletions.
\item For every fixed Frege system $\mathcal F$, an $\mathcal F$-refutation of
$F$ with formula deletion, of symbol size $S$, in which every configuration has
at most $\varepsilon_0 n-2$ distinct non-atomic subformulas, translates in
polynomial time into a $\mathrm{DBC}^-$ refutation of $F$ with
$O_{w,c_1,\mathcal F}(S+n)$ steps and one initial batch of input deletions.
\end{enumerate}
\end{theorem}

Theorem~\ref{thm:main-skolem}, with these explicit bounds, is formally verified
(Section~\ref{sec:lean}). The bounds depend on $c_1$ only through $d_0$, so
that for constant $W$ they remain polynomial up to $m=O(n\log n)$ clauses, with
live budget $\varepsilon_0 n-2=\Omega(n/\log n)$.

The proof frees linearly many names at once. A greedy argument finds a set $U$
of at least $\varepsilon_0n$ variables of the input that occur in at most $d_0$
clauses each, no two in a common clause (\cref{lem:low-deg-indep}); adding the
Davis--Putnam resolvents on $U$ and deleting the clauses that meet $U$ costs
$O(n)$ steps and leaves an unsatisfiable formula without $U$. A variable
$v\in U$ is then read as its Skolem function
$\psi_v=\bigwedge\{D:D\vee\neg v\in F\}$, the live extension variables of the
source are hosted by the other variables of $U$, and every source clause is
represented, behind two guard variables of $U$, by the clauses that exclude its
falsifying assignments on a scope of at most $|Q|s_0$ variables. Each source
step is simulated by $2^{O(W)}$ blocked-clause, RUP and deletion steps on these
representations, and no input clause is deleted after the initial batch. The
variables used are those of the input; no padding is involved.

Fix an order $x_1,\dots,x_n$ of the variables. A \emph{streaming line} with $b$
state bits has at most $k$ components; each is a deterministic automaton with
states $\{0,\dots,2^b-1\}$ that reads $\alpha(x_1),\dots,\alpha(x_n)$, and the
line holds under $\alpha$ if its acceptance condition holds for the final
states. A \emph{streaming refutation} adds input axioms implied by input
clauses on at most $w_0$ variables, adds lines implied by two active lines,
deletes lines, and ends with the rejecting line $\bot$ without components
(Definition~\ref{def:streaming}); its configuration space $s_{\mathrm{cfg}}$ is
the largest number of active lines.

\begin{theorem}[Bundled simulation of streaming lines]\label{thm:main-stream}
Fix integers $w\ge 2$, $b,k\ge 1$, $w_0\ge 0$ and a real $c_1>0$, and let
$d_0,s_0,\varepsilon_0$ be as in Theorem~\ref{thm:main-skolem}. Let $F$ be an
unsatisfiable $w$-CNF on $n$ variables with $m\le c_1 n$ clauses, and $\Pi$ an
$S$-step streaming refutation of $F$ with $b$ state bits, at most $k$
components per line and configuration space $s_{\mathrm{cfg}}$. Put
$B=4kbs_{\mathrm{cfg}}/\varepsilon_0$ and $W=\max\{6kb,\,2kb+w_0\}+B$. Then $F$
has a $\mathrm{DBC}^-$ refutation with at most
\[
  2^{B+1}+\tfrac14 nd_0^2+m+3+S(2n+1)\cdot 2^{2W+3}\cdot 2^{(W+1)(s_0+1)+2}
\]
steps, all of width at most $\max\{2w-2,(W+1)s_0+2\}$, that deletes input
clauses only in one initial batch. Given the transition tables of the lines, it
is constructible in time $\mathrm{poly}(|F|+|\Pi|)\cdot 2^{O(W)}$. Thus the
width is $O_{w,c_1,w_0}(kbs_{\mathrm{cfg}})$ and the number of steps is
$O_{w,c_1}(n)+Sn\cdot 2^{O_{w,c_1,w_0}(kbs_{\mathrm{cfg}})}$.
\end{theorem}

\begin{corollary}[Instances]\label{cor:stream-instances}
The bounds of Theorem~\ref{thm:main-stream} hold for
\begin{enumerate}
\item modular linear resolution $\mathrm{Res}(\mathrm{MOD}_p)_k$~\cite{is20},
$p\ge 2$, with $b=\lceil\log_2 p\rceil$, whose lines add an arbitrary clause to
at most $k$ equations, with $k+1$ in place of $k$ (with $k$ if there are no
such clauses);
\item cutting planes~\cite{cct87} with lines of degree below $2^b$, with $k=1$,
for any sound rules, such as addition, multiplication, division with rounding up
(Chv{\'a}tal--Gomory cuts~\cite{gom58,chv73}), saturation and weakening;
\item ordered decision diagrams in the order $x_1,\dots,x_n$ with at most $2^b$
nodes per level, with $k=1$, under conjunction, weakening and
projection~\cite{akv04}.
\end{enumerate}
\end{corollary}

Theorem~\ref{thm:main-stream} and Corollary~\ref{cor:stream-instances}, with
these explicit bounds, are formally verified (Section~\ref{sec:lean}). Since a
proof tree with $S$ nodes can be evaluated in configuration space
$\lfloor\log_2 S\rfloor+2$ (Lemma~\ref{lem:tree-pebble}), we obtain:

\begin{corollary}[Tree-like and logarithmic-space refutations]\label{cor:tree-stream}
For fixed $w$, $b$, $k$, $w_0$ and $c_1$, on unsatisfiable $w$-CNFs with
$m\le c_1 n$ clauses, $\mathrm{DBC}^-$ (hence $\mathrm{DRAT}^-$,
$\mathrm{DPR}^-$ and $\mathrm{DSR}^-$) polynomially simulates
\begin{enumerate}
\item streaming refutations of configuration space $O(\log n)$, and
\item tree-like streaming refutations.
\end{enumerate}
This applies to $\mathrm{Res}(\mathrm{MOD}_p)_k$ for fixed $p$ and $k$, to
cutting planes of constant degree and to ordered decision diagrams of constant
width.
\end{corollary}

\begin{corollary}[Counting principles]\label{cor:counting}
The following unsatisfiable CNFs have polynomial-size $\mathrm{DBC}^-$
refutations, and hence polynomial-size $\mathrm{DRAT}^-$, $\mathrm{DSPR}^-$,
$\mathrm{DPR}^-$ and $\mathrm{DSR}^-$ refutations.
\begin{enumerate}
\item The direct encoding of every inconsistent system of linear equations of
bounded width modulo a fixed $p$, and every bounded-width CNF with $O(n)$
clauses in which such a system is implied by clauses on boundedly many
variables.
\item The even colouring formulas of graphs of bounded degree, and the perfect
matching formulas of graphs of bounded degree with an odd number of vertices,
of bipartite graphs of bounded degree with sides of different sizes, in
particular of mutilated chessboards, and of $p$-uniform hypergraphs of bounded
degree whose number of vertices is not divisible by $p$.
\item The graph pigeonhole formulas of all bipartite graphs in which every
pigeon has bounded degree, with no condition on the hole degrees, and their
functional and onto variants.
\end{enumerate}
In~(1) and~(2) the refutations have $|F|+O(n^2)$ steps and constant width
(Corollary~\ref{cor:linsys}); part~(3) is Theorem~\ref{thm:all-gphp}, which
uses cutting planes with degrees of logarithmic bit length in constant
configuration space.
\end{corollary}

Polynomial-size $\mathrm{SPR}^-$ refutations of Tseitin formulas and of the
parity principle are due to Buss and Thapen~\cite[Theorems~4.6 and~4.10]{bt},
who also refute even colouring formulas in $\mathrm{DSPR}^-$; odd perfect
matching formulas of bounded degree are close to Tseitin formulas, and the
mutilated chessboard has set-blocked refutations without new
variables~\cite{bbkl26}. The general bounded-width systems modulo two, such as
3-XOR systems, whose $\mathrm{DSPR}^-$ and $\mathrm{DSR}^-$ complexity Buss and
Thapen~\cite[Section~6]{bt} list as open, the systems modulo $p\ge3$ and the
graph pigeonhole formulas with unbounded hole degrees are new. The
simulations also extend to formulas of any density and width that contain a
linear-size pool of low-degree variables no two of which share a clause
(\cref{thm:v10-extensions}); this is what removes every condition on the hole
degrees in~(3). In the other direction, cutting planes does not polynomially
simulate $\mathrm{DBC}^-$: clique--colouring formulas have
$\mathrm{DBC}^-$ refutations with $O(k^3M^2)$ steps
(\cref{prop:clique-coloring}), while for suitable $k$ their cutting-planes
refutations have exponential size~\cite{pud97}. Nor does DAG-like
$\mathrm{Res}(\oplus)$: the bit-pigeonhole formulas have polynomial-size
$\mathrm{SPR}^-$ refutations~\cite[Theorem~4.4]{bt}, while every DAG-like
$\mathrm{Res}(\oplus)$ refutation of the formula with $n$ holes has size
$2^{\Omega(n/\log^2 n)}$~\cite{bra26}.

% ==============================================================================
\section{Formal verification}\label{sec:lean}

The results of this paper are formalized in Lean~4~\cite{lean4} with
Mathlib~\cite{mathlib}, version~4.36.0. The development has about 28000 lines,
contains no \texttt{sorry}, and the 106 audited results depend only on the
axioms \texttt{propext}, \texttt{Classical.choice} and \texttt{Quot.sound}.

\paragraph*{Trusted definitions.}
A reader must check that the definitions match the text; everything else is
checked by Lean. Literals are pairs of a variable and a sign, and clauses and
databases are finite sets. Unit propagation is defined twice, as the inductive
closure of the unit rule and as the operational procedure on
$\Gamma|_{\alpha_C}$, and the two are proved equivalent. Substitutions are
arbitrary maps from variables to $\{0,1\}\cup\mathrm{Lits}$. The six rules,
$\mathrm{WSR}$ steps, set-blocked clauses, the deletion systems with budget
$e$, clause space, $\mathrm{DER}$, Frege systems and streaming lines are
defined as in the text; the extension rule of $\mathrm{DER}$ is stated
semantically, as conservativity in the new variable. \Cref{app:lean} describes
the encodings and lists the Lean names of all formalized results.

\paragraph*{Scope.}
Every theorem, lemma, proposition and corollary of
\cref{sec:prelim,sec:main-sim,sec:fresh,sec:sparse} is formalized with its
explicit bounds, together with the soundness of all systems involved. Lean
verifies the existence and size of the translated proofs, not the running time
of the translations, and the asymptotic readings of the explicit bounds are left
to the reader. Not formalized are part~(3) of \cref{thm:local-pool-skolem},
\cref{cor:tree-frege,cor:banded-poly}, and some remarks.

\paragraph*{Effect on the proofs.}
The formalization shaped several proofs. The normalization of witnesses and the
proof of \cref{thm:step-sim} with a switch inside $C$ were found during the
formalization; an earlier formal proof used a switch outside $C$ and two
Davis--Putnam eliminations, with $(|\Gamma|+1)^4$ in place of $(|\Gamma|+1)^2$.
So were the rare switch of \cref{thm:step-sim}(3), the at-most-one lines of
\cref{lem:amo}, and the observation that only the clauses containing $\neg v$
enter the Skolem scope, which improved the exponent in
\cref{thm:all-gphp} from $O(d^4)$ to $O(d^2)$.

% ==============================================================================
\section{Conclusion}\label{sec:discussion}

Without new variables, deletion blocked-clause proofs, $\mathrm{DRAT}^-$,
$\mathrm{DSPR}^-$, $\mathrm{DPR}^-$, $\mathrm{DSR}^-$ and weak substitution
redundancy with deletion form one polynomial-simulation class, at every
constant fresh-variable budget. Lower bounds for $\mathrm{DSR}^-$ are thus lower
bounds for $\mathrm{DBC}^-$, which uses only blocked-clause additions, RUP and
deletion, and $\mathrm{DSR}^-$ simulates $\mathrm{ER}$ exactly when extension
variables can always be recycled into $n+O(1)$ names
(\cref{cor:er-iff}), equivalently when $\mathrm{DBC}^-$ is algorithmically
closed under restrictions~\cite{bt}. A family that separates $\mathrm{ER}$ or
Frege from $\mathrm{DSR}^-$ must use many names in every schedule; on sparse
formulas it must also keep linearly many extension variables or subformulas
live, and superpolynomial $\mathrm{DBC}^-$ lower bounds on sparse formulas
would imply lower bounds for tree-like and logarithmic-space
$\mathrm{Res}(\mathrm{MOD}_p)_k$, cutting planes of constant degree and ordered
decision diagrams of constant width at once. The theorems behind these
statements are formally verified in Lean~4, with explicit bounds.

% ==============================================================================

% ==============================================================================
\section*{Acknowledgements}
Generative AI was used extensively for mathematical reasoning,
the development and checking of proofs, the Lean formalization, computational
tests of the simulation algorithms on finite instances, and drafting the
manuscript; the author directed the investigation and checked the results. The
constructions of \cref{thm:step-sim} were also run on random instances and
checked with an independent checker and with DRAT-trim~\cite{whh}.

\appendix

\section{Proofs for Section~\ref{sec:prelim}}\label{app:prelim}

\basicprops*

\begin{proof}
(1) $Q=C$ gives $\top$. For $Q\in\Gamma$ with $C\vee\sigma Q\ne\top$, unit
propagation on $\Gamma|_{\alpha_C}$ under $\alpha_{\sigma Q}$ lifts to unit
propagation on $\Gamma$ under $\alpha_{C\vee\sigma Q}=\alpha_C\cup\alpha_{\sigma Q}$.

(2) If $\beta\not\models C$ and $\beta\circ\sigma$ falsified some
$Q\in\Gamma\cup\{C\}$, then no literal of $Q$ maps to a value true under
$\beta$, so $\sigma Q\ne\top$ and $\beta$ falsifies $C\vee\sigma Q$,
contradicting $\Gamma\vdash_1 C\vee\sigma Q$ and the soundness of unit
propagation.

(3) The first claim is immediate. Let $D\in\Gamma$ with $\sigma D\ne\top$
for $\sigma=\omega$. Every literal of $D$ over $\vars(C)$ is then false under
$\omega$, so it lies in $C\setminus\{\ell\}$ or equals $\neg\ell$. If
$\neg\ell\notin D$, then $D|_{\alpha_C}=\omega D$ is a clause of
$\Gamma|_{\alpha_C}$, and $D\subseteq C\vee\omega D$. If $\neg\ell\in D$, then
$C\vee\omega D=C\vee(D\setminus\{\neg\ell\})$ is RUP by the RAT condition, and
the conflict on $\Gamma$ under $\alpha_C\cup\alpha_{\omega D}$ projects to a
conflict on $\Gamma|_{\alpha_C}$ because the assignment stays consistent.

(4) Specializing an outside variable to $0$ either makes $\sigma Q=\top$ or
removes from $C\vee\sigma Q$ literals over variables absent from $\Gamma$,
which unit propagation in $\Gamma$ never uses.

(5) Let $Q\in\Gamma\cup\{C\}$ with $\sigma^C Q\ne\top$. If $\sigma Q$ contained
$1$ or a complementary pair, then $\sigma^C Q$ would contain $1$ or a
complementary pair; so $\sigma Q\ne\top$. No literal of $\sigma Q$ has its
negation in $C$, since it would become $1$, and the literals of $\sigma Q$
outside $C$ are unchanged. Hence $C\vee\sigma^C Q=C\vee\sigma Q$.
\end{proof}

\ratindbc*

\begin{proof}
Write $C_0=C\setminus\{\ell\}$. (1) For each bad $D$ add $C\vee B_D$ (RUP by
the RAT condition), then $C_0\vee B_D$ (the resolvent of $C\vee B_D$ and $D$ on
$\ell$), and the weakenings $D\vee\neg m$ for $m\in C_0\setminus D$. (2) Delete
the bad clauses. A weakening $D\vee\neg m$ is never bad, since
$C_0\vee B_D\vee\neg m$ contains $m$ and $\neg m$; so this deletes no clause
added in~(1). (3) Add $C$ by BC on $\ell$: every active clause containing
$\neg\ell$ is a non-bad clause of $\Gamma$ or a weakening $D\vee\neg m$, whose
resolvent with $C$ contains $m$ and $\neg m$. (4) Re-add each bad $D$ by RUP:
under $\alpha_D$, the weakenings set every $m\in C_0\setminus D$ to false,
which falsifies $C_0\vee B_D$. (5) Delete everything outside $\Gamma\cup\{C\}$.
No case distinction is needed. The phases use at most $b(n+2)$, $b$, $1$, $b$
and $b(n+2)$ steps.
\end{proof}

% ==============================================================================
\section{Proofs for Section~\ref{sec:main-sim}}\label{app:main-sim}

\begin{lemma}[Substituted resolvent]\label{lem:subst-res}
Let $C,A,B$ be clauses, $g$ a variable and $\sigma$ a substitution, and suppose
that for each $X\in\{A\vee g,\ B\vee\neg g\}$ the clause $C\vee\sigma X$
belongs to $\Gamma$ whenever it is not $\top$. If $C\vee\sigma(A\vee B)\ne\top$,
then $\Gamma\vdash_1 C\vee\sigma(A\vee B)$.
\end{lemma}

\begin{proof}
Put $T=C\vee\sigma A\vee\sigma B$ and $\lambda=\sigma(g)$. If $\lambda=0$, then
$C\vee\sigma(A\vee g)=C\vee\sigma A\subseteq T$ is in $\Gamma$; $\lambda=1$ is
symmetric. If $\lambda$ is a literal in $T$, then $\neg\lambda\notin T$,
$C\vee\sigma A\vee\lambda\subseteq T$ is not $\top$ and lies in $\Gamma$;
$\neg\lambda\in T$ is symmetric. Otherwise both $C\vee\sigma A\vee\lambda$ and
$C\vee\sigma B\vee\neg\lambda$ are in $\Gamma$, and $T$ contains their
resolvent.
\end{proof}

\begin{lemma}[In-place routing]\label{lem:branch-routing}
Let $W$ be a set of variables, $g\notin W$, $N$ a set of nontautological
clauses each containing $\neg g$, $S\subseteq W$ with $|S|<|W|$, and $R$ a set
of nontautological clauses over $S$. Let $f$ map each $u\in S$ to a literal
over $W$, with distinct variables for distinct $u$, and extend it to literals
by $f(\neg u)=\neg f(u)$. Then at most $2|S|(2|R|+4)$ BC, RUP and deletion
steps over $W\cup\{g\}$ transform $N\cup\{g\vee D:D\in R\}$ into
$N\cup\{g\vee f(D):D\in R\}$.
\end{lemma}

\begin{proof}
Suppose the $+g$ bodies avoid a variable $t\in W$, and let $s\in W$, $s\ne t$,
and $\eta\in\{\pm1\}$. The \emph{move} $s\mapsto t^\eta$ adds
$g\vee\neg t\vee s^\eta$ by BC on $\neg t$ and $g\vee t\vee\neg s^\eta$ by BC
on $t$ (the only opposing $+g$ clause is the first one, and the resolvent
contains $s^\eta$ and $\neg s^\eta$). It then adds $g\vee E[s\mapsto t^\eta]$
for every body $E$ by RUP from $g\vee E$ and these two clauses, and deletes the
old clauses mentioning $s$ and the two temporary clauses. This takes at most
$2|R|+4$ steps.

Maintain a current literal map $\pi$ on $S$, injective on variables and
initially the identity, with $+g$ bodies $\{\pi(D)\}$. Place the elements
$u\in S$ one by one. If $\pi(u)=f(u)$ there is nothing to do. If the variable
of $f(u)$ is unused, one move puts $u$ there with the right sign. Otherwise
first move the current occupant of that variable, which may be $u$ itself when
only the sign is wrong, to an unused variable, which exists because $|S|<|W|$,
and then move $u$. An element already in place is never moved again, since its
variable is the target of no other element. So at most $2|S|$ moves are needed.
\end{proof}

\branchinvert*

\begin{proof}
For $u\in Y$ let $F_u=\{y\in Y:\sigma(y)\in\{u,\neg u\}\}$ be its \emph{fiber},
let $W=\{u\in Y:F_u\ne\emptyset\}$, and choose a \emph{representative}
$i(u)\in F_u$ for every $u\in W$. Put $\tau(u)=i(u)^\varepsilon$ where
$\sigma(i(u))=u^\varepsilon$. Then $\tau(\sigma(\ell))=\ell$ for every literal
$\ell$ over a representative, $\tau$ is injective on variables because fibers
are disjoint, the clauses $\sigma Q$ are over $W$, and $|W|<|Y|$ by assumption.

\emph{Routing.} By Lemma~\ref{lem:branch-routing} with $S=W$, at most
$2|W|(2|\mathcal F|+4)$ steps turn the $+g$ branch into $\{g\vee\tau(\sigma Q)\}$.
Every $+g$ clause now mentions only $g$ and representatives.

\emph{Ties.} For each $y\in Y$ that is not a representative add, by BC on the
$y$-literal, $g\vee y^b$ if $\sigma(y)=b\in\{0,1\}$ (reading $y^1=y$,
$y^0=\neg y$), and otherwise $g\vee\neg y\vee\tau(\sigma(y))$ and
$g\vee y\vee\neg\tau(\sigma(y))$. No other $+g$ clause mentions $y$, and the
two clauses for $y$ resolve to a tautology.

\emph{Inversion.} Let $Q\in\mathcal F$. Under $g=0$ and $\alpha_Q$, the ties
make every literal of $\tau(\sigma Q)$ false if $\sigma Q\ne\top$, and
otherwise falsify a clause $g\vee y^b$ or make a pair $\tau(x),\neg\tau(x)$
false. Hence $g\vee Q$ is RUP; add it and then $Q$, the resolvent with
$\neg g\vee Q$, for all $Q\in\mathcal F$, and delete every clause mentioning
$g$.

Routing takes at most $(|Y|-1)(4|\mathcal F|+8)$ steps, the ties $2|Y|$, the
additions $2|\mathcal F|$ and the deletions $3|\mathcal F|+2|Y|$.
\end{proof}

\stepsim*

\begin{proof}
If $C=\bot$, the check for $Q=C$ is $\Gamma\vdash_1\bot$. Let $C\ne\bot$, and
let $\sigma$ be normalized (Lemma~\ref{lem:basic-props}). Then, for every
clause $Q$ over $V$ with $\sigma Q\ne\top$, the clause $\sigma Q$ avoids
$\vars(C)$ and $C\vee\sigma Q\ne\top$.

(2) Put $\mathcal F=\Gamma\cup\{C\}$. Add $C\vee\sigma Q$ for $Q\in\mathcal F$
with $\sigma Q\ne\top$ (guarded condition). Add $\neg g\vee C$ by BC on
$\neg g$ and $g\vee\neg\ell$ for $\ell\in C$ by BC on $g$. Add $\neg g\vee Q$
for $Q\in\Gamma$ and $g\vee\sigma Q$ for $Q\in\mathcal F$ by RUP: under $g=0$
the binary clauses falsify $C$, which falsifies $C\vee\sigma Q$. Delete
everything outside the two branches of Lemma~\ref{lem:branch-invert} for $Y=V$
and $\mathcal F$. Its hypothesis holds because no variable of $C$ is the
variable of a value of $\sigma$, and it yields $\Gamma\cup\{C\}$.

(1) Flipping the sign of one variable maps BC, RUP and deletion steps to steps
of the same kind, and guarded $\mathrm{SR}$ additions to guarded $\mathrm{SR}$
additions with the conjugate witness. We may therefore assume that $C$ contains
a positive literal $u$.

\emph{Case $|C|\ge 2$.} Write $C=u\vee C_0$ and $Y=V\setminus\{u\}$. For a set
$\Phi$ of clauses let $\Phi_0$ be its clauses without $u$, let
$\mathcal P_u(\Phi)=\{A:A\vee u\in\Phi\}$,
$\mathcal N_u(\Phi)=\{B:B\vee\neg u\in\Phi\}$, and let
$\mathrm{DP}_u(\Phi)=\Phi_0\cup\{A\vee B\ne\top:A\in\mathcal P_u(\Phi),\,B\in\mathcal N_u(\Phi)\}$.
Put $\Gamma'=\mathrm{DP}_u(\Gamma)$ and
\[
  \mathcal F'=\mathrm{DP}_u(\Gamma\cup\{C\})=\Gamma'\cup\{C_0\vee B\ne\top:B\in\mathcal N_u(\Gamma)\}.
\]
The clauses of $\mathcal F'$ are over $Y$, those outside $\Gamma'$ contain
$C_0$, and $\neg u\vee Q'$ contains a clause of $\Gamma$ for every
$Q'\in\mathcal F'$. If $p$ and $q$ clauses of $\Gamma\cup\{C\}$ contain $u$ and
$\neg u$, then $|\mathcal F'|\le |\Gamma|+1-p-q+pq$, so
$4|\mathcal F'|\le (|\Gamma|+1)^2+4$.

\emph{Step 1 (elimination).} Add $C\vee\sigma Q$ for $Q\in\Gamma\cup\{C\}$ with
$\sigma Q\ne\top$ (guarded condition), and then $C\vee\sigma Q'$ for
$Q'\in\mathcal F'$ with $\sigma Q'\ne\top$ (present, or RUP by
Lemma~\ref{lem:subst-res}). Add $\Gamma'\setminus\Gamma$ (resolvents of
$\Gamma$) and $\neg u\vee Q'$ for the clauses $Q'\in\mathcal F'$ that contain
$C_0$ (weakenings). Delete everything outside
\[
  \Delta_0=\Gamma'\cup\{\neg u\vee Q':Q'\in\mathcal F',\,C_0\subseteq Q'\}\cup\{C\vee\sigma Q':Q'\in\mathcal F',\,\sigma Q'\ne\top\}.
\]

\emph{Step 2 (switch).} Every clause of $\Delta_0$ with $\neg u$ contains
$C_0$, so $u\vee\neg m$ is blocked on $u$ for every $m\in C_0$; add these
clauses. Add $\neg u\vee Q'$ for $Q'\in\Gamma'$ (weakenings) and
$u\vee\sigma Q'$ for $Q'\in\mathcal F'$ by RUP: under $u=0$ the binary clauses
falsify $C_0$, hence $C$, which falsifies $C\vee\sigma Q'$. Delete everything
outside $\{\neg u\vee Q':Q'\in\mathcal F'\}\cup\{u\vee\sigma Q':Q'\in\mathcal F',\,\sigma Q'\ne\top\}$.

\emph{Step 3 (branch).} Lemma~\ref{lem:branch-invert}, with the switch $u$ and
the set $\mathcal F'$, turns the database into $\mathcal F'$: the values of
$\sigma$ avoid $u$ and the variables of $C_0\ne\bot$.

\emph{Step 4 (restoring $u$).} Add $A\vee u$ for $A\in\mathcal P_u(\Gamma\cup\{C\})$
by BC on $u$, and $B\vee\neg u$ for $B\in\mathcal N_u(\Gamma)$ by RAT on
$\neg u$; the resolvents $A\vee B$ are tautologies or lie in $\mathcal F'$.
Delete $\mathcal F'\setminus(\Gamma\cup\{C\})$.

Steps~1 and~2 take at most $3|\Gamma|+7|\mathcal F'|+2n+2$ steps, Step~3 at
most $(4n+1)(|\mathcal F'|+3)$, and Step~4 at most
$p+q((2n+8)p+1)+|\mathcal F'|+1$ by Lemma~\ref{lem:rat-in-dbc}. Since
$4pq\le(|\Gamma|+1)^2$, the total is at most
\[
  \beta(n,|\Gamma|)=2n(|\Gamma|+1)^2+6(|\Gamma|+1)^2+18n+4|\Gamma|+17.
\]

\emph{Case $|C|=1$.} Let $C=\{u\}$. If $V=\{u\}$, then $\sigma(u)$ is a
constant. If no clause of $\Gamma$ contains $\neg u$, $C$ is blocked. Otherwise
$\{\neg u\}\in\Gamma$, and the check for $Q=C$ (if $\sigma(u)=0$) or for
$Q=\{\neg u\}$ (if $\sigma(u)=1$) is $\Gamma\vdash_1 C$. If $V\ne\{u\}$, pick
$x\in V\setminus\{u\}$. The clause $u\vee x$ is guarded $\mathrm{SR}$ w.r.t.\
$\Gamma$, and $u\vee\neg x$ is guarded $\mathrm{SR}$ w.r.t.\
$\Gamma\cup\{u\vee x\}$, both with the witness $\sigma$, because each of their
checks is a weakening of a check for $C$. Add them by the first case, add their
resolvent $C$ by RUP, and delete them. This takes at most
$\beta(n,|\Gamma|)+\beta(n,|\Gamma|+1)+3$ steps.

In all cases the number of steps is at most $100(n+1)(|\Gamma|+1)^2$, and
in~(2) at most $100(n+1)(|\Gamma|+2)$.

(3) In the case $|C|\ge2$ of~(1), let $p'$ and $q'$ clauses of
$\Gamma\cup\{C\}$ contain the switch literal and its negation. Then
$|\mathcal F'|\le|\Gamma|+1+p'q'$, and the count above gives at most
$21(n+1)(|\Gamma|+1+p'q')$ steps. Now let $x\in V$ and $C\ne\bot$. If
$x\in\vars(C)$ and $|C|\ge2$, take the switch over $x$. If $x\notin\vars(C)$,
then, as in the case $|C|=1$, the clauses $C\vee x$ and $C\vee\neg x$ are
guarded $\mathrm{SR}$ with the witness $\sigma$, one after the other; add them
with the switches $x$ and $\neg x$, add their resolvent $C$ by RUP, and delete
them. If $C$ is a unit clause over $x$, proceed as in the case $|C|=1$ with
the switch over $x$. At most two runs are needed, each with
$p'q'\le(p+2)(q+2)$, which gives the first bound. For the second, the numbers
$p+q$ of the variables $x\in V$ add up to at most $\|\Gamma\|$, so some $x$
has $p+q\le\|\Gamma\|/n$, and then $(p+2)(q+2)\le\frac14(p+q+4)^2$. The formal
proof checks all constants.
\end{proof}

\begin{remark}[Faster cases in place]\label{rem:special-witness}
By Theorem~\ref{thm:step-sim}(3) a step costs $O(n|\Gamma|)$ in place unless
every variable of $V$ occurs often with both signs; in particular this holds
when some variable of $V$ does not occur in $\Gamma$. A
witness that changes a single variable
$x$ needs no switch at all: at most $(2n+8)|\Gamma|+5$ steps over $V$ suffice.
Indeed, if $x\notin\vars(C)$, or if the literal $\ell\in C$ over $x$ has
$\sigma(\ell)\in\{0,\ell\}$, the check for $Q=C$ gives $\Gamma\vdash_1 C$. If
$\sigma(\ell)\in\{1,\neg\ell\}$, the checks for the clauses $D\ni\neg\ell$ say
that $C$ is RAT on $\ell$. If $\sigma(\ell)=m$ is a literal over another
variable, they say that $C\vee\neg m$ is RAT on $\ell$, and the check for $C$
gives $\Gamma\vdash_1 C\vee m$: add $C\vee\neg m$ by
Lemma~\ref{lem:rat-in-dbc}, then $C\vee m$ and $C$ by RUP, and delete the two
auxiliary clauses.
\end{remark}

\wsrsbc*

\begin{proof}
(1) Let $\omega$ agree with $\alpha_C$ on $\vars(C\setminus L)$ and make every
literal of $L$ true, so that $\omega C=\top$. For $D\in\Gamma$: if $D$ meets
$L$, then $\omega D=\top$; if $D$ meets $\overline L$ but not $L$, the
complementary pair of $(C\setminus L)\cup(D\setminus\overline L)$ puts a
literal $\neg m$, $m\in C\setminus L$, into $D$, and again $\omega D=\top$;
otherwise $\omega D=D|_{\alpha_C}$.

(2) By Lemma~\ref{lem:basic-props}(4), applied to each check, we may assume
$\sigma(v)\in\{0,1\}\cup\mathrm{Lits}(V)$. While $\Gamma$ is intact, add by RUP
the nontautological clauses $C\vee\sigma Q$ for
$Q\in(\Gamma\setminus\Delta)\cup\{C\}$ with $\sigma Q\ne\top$, and delete
$\Delta$. With respect to the resulting database $\Gamma_1$, of at most
$2|\Gamma|+1$ clauses, $C$ is guarded $\mathrm{SR}$ with $\sigma$: the checks
for $(\Gamma\setminus\Delta)\cup\{C\}$ are members of $\Gamma_1$, and for an
added clause $C\vee\sigma Q$ the check contains the check $C\vee\sigma C$.
Apply Theorem~\ref{thm:step-sim} to $\Gamma_1$ and delete the added clauses.
\end{proof}

% ==============================================================================
\section{Proofs for Section~\ref{sec:fresh}}\label{app:fresh}

\elimfresh*

\begin{proof}
For a database $\Gamma$ and a variable $z$ let $\mathrm{DP}_z(\Gamma)$ be the
Davis--Putnam elimination of $z$ from $\Gamma$, as in the proof of
Theorem~\ref{thm:step-sim}. After each step $t$ the target database is
$\mathrm{DP}_z(\Gamma_t)$ for a variable $z$ outside $V_0$ such that at most $e$
other variables outside $V_0$ occur in $\Gamma_t$. While $\Gamma_t$ has at most
$e$ such variables, $z$ may be any absent variable and the target database is
$\Gamma_t$; a step that brings in an $(e+1)$-st one makes it the new $z$. A step
of the source, with clause $C$, is simulated over its variables other than $z$.
\begin{itemize}
\item A deletion deletes the resolvents that disappear.
\item Let $z\notin\vars(C)$. A RUP clause stays RUP: where unit propagation in
$\Gamma_t$ uses $A\vee z$ to propagate $z$ and then $B\vee\neg z$ to propagate a
literal, the resolvent $A\vee B$ propagates it directly, and if $A\vee B$ is a
tautology, the literal is already propagated or there is a conflict. A clause
blocked on $\ell$ stays blocked: a resolvent containing $\neg\ell$ comes from a
clause of $\Gamma_t$ containing $\neg\ell$, and the complementary pair that this
clause gives does not involve $z$.
\item Let $C=D\vee k$ with $k$ a literal over $z$. The new clauses are the
nontautological $D\vee B$ with $B\vee\neg k\in\Gamma_t$. If $C$ is RUP, so is
every $D\vee B$. If $C$ is blocked on $k$, they are tautologies. If $C$ is
blocked on $\ell\in D$, every $D\vee B$ is RAT on $\ell$: a clause of
$\mathrm{DP}_z(\Gamma_t)$ containing $\neg\ell$ is a clause of $\Gamma_t$, which
gives a tautology, or a resolvent $P\vee N$ with $P\vee k$ and $N\vee\neg k$ in
$\Gamma_t$; if $\neg\ell\in P$, blocking gives a tautology again, and otherwise
the RAT clause contains the resolvent $P\vee B$, a tautology or a clause of
$\mathrm{DP}_z(\Gamma_t)$. Lemma~\ref{lem:rat-in-dbc} expands these at most $s$
RAT steps.
\end{itemize}
As $|\mathrm{DP}_z(\Gamma_t)|\le s+s^2$, a step costs at most
$s\bigl((2n_0+2e+8)(s^2+2s)+1\bigr)\le(2n_0+2e+9)(s+2)^3$ steps, and in the
end $\bot\in\mathrm{DP}_z(\Gamma_S)$.
\end{proof}

\begin{remark}[Limits of the elimination]\label{rem:proj-limit}
Each application of Theorem~\ref{thm:elim-fresh} squares the clause space, so
iterating it is polynomial only for a constant number of fresh variables. A
database over fewer variables equivalent to the projection of a source database
can be large: for $k\ge1$ and $e=\lceil\log_2 k\rceil$ variables
$z_1,\dots,z_e$, let $g$ map $\{0,1\}^e$ onto $\{1,\dots,k\}$ and $B_\tau$ be the
clause over $z_1,\dots,z_e$ falsified only by $\tau$; the $2^{e+1}$ clauses
$B_\tau\vee a_{g(\tau),0}$ and $B_\tau\vee a_{g(\tau),1}$ project to
$\bigvee_{i\le k}(a_{i,0}\wedge a_{i,1})$, and every CNF for it has at least
$2^k$ clauses (Remark~\ref{rem:width-role}). This database is satisfiable. In a
refutation every database is unsatisfiable, since the steps preserve
satisfiability, so its projection is equivalent to $\bot$; the example limits
the method, not refutations. Freeing a set $U$ as in
Lemma~\ref{lem:low-deg-indep} works in both directions when the alphabet of
$\mathrm{DP}_U(F)$ is taken to be $V\setminus U$: $\mathrm{DP}_U(F)$ has a
refutation in which the variables of $U$ are fresh if and only if $F$ has a
$\mathrm{DBC}^-$ refutation, up to polynomial factors. One direction is
Remark~\ref{rem:width-role}; for the other, restore $F$ by BC and RAT steps as
in Step~4 of the proof of Theorem~\ref{thm:step-sim}, and replay. (With the
alphabet $\vars(\mathrm{DP}_U(F))$ the budget would also have to cover
variables of $V\setminus U$ that occur only together with $U$.)
\end{remark}

\begin{remark}[Restrictions and extended resolution]\label{rem:restrictions-er}
The padding argument of Buss and Thapen~\cite[Theorem~2.4]{bt} gives:
$\mathrm{DBC}^-$ polynomially simulates $\mathrm{ER}$ if and only if a
polynomial-time algorithm maps every $\mathrm{DBC}^-$ refutation of a CNF $H$
and every literal $\ell$ to a $\mathrm{DBC}^-$ refutation of $H|_\ell$. If
$\mathrm{DBC}^-$ simulates $\mathrm{ER}$, translate into $\mathrm{ER}$, which
simulates $\mathrm{DRAT}$~\cite{krh}, restrict, and translate back. Conversely,
for an $\mathrm{ER}$ refutation $\Pi$ of $F$ with extension variables
$z_1,\dots,z_E$ and a new variable $y$, the CNF
$H=F\cup\{y\vee z_j,\,y\vee\neg z_j:j\le E\}$ has the $\mathrm{DBC}^-$
refutation that deletes the clauses containing $y$ and then replays $\Pi$, each
extension clause being blocked on its new literal; and $H|_y=F$.
\end{remark}

\restrict*

\begin{proof}
Relative to the variables of $H|_\ell$, the other variables of $H$ are fresh,
and $H$ is reached from $H|_\ell$ in $\mathrm{DBC}_c$: add the clauses of $H$
containing $\ell$ by BC on $\ell$, as no clause contains $\neg\ell$, add the
clauses $\neg\ell\vee B$ of $H$ by RUP, as $B\in H|_\ell$, and delete the
remaining clauses of $H|_\ell$ outside $H$. Append the refutation of $H$, which
has budget $c$ relative to the variables of $H|_\ell$, and apply
Theorem~\ref{thm:elim-fresh} $c$ times.
\end{proof}

In the padding formula of Remark~\ref{rem:restrictions-er}, setting $y$ removes
all extension variables, so Theorem~\ref{thm:restrict} does not apply. A
simulation of $\mathrm{ER}$ in $\mathrm{DBC}^-$ must handle restrictions that
remove many variables at once. With deletion the padding can be a single clause:
for fresh $z_1,\dots,z_b$, a $\mathrm{DBC}_b$ refutation of $F$ is essentially a
$\mathrm{DBC}^-$ refutation of $F\cup\{z_1\vee\dots\vee z_b\}$ (delete the new
clause and use its variables as the fresh ones; conversely add it by BC), so
$\mathrm{DBC}^-$ simulates $\mathrm{ER}$ if and only if such a clause can always
be removed from $\mathrm{DBC}^-$ refutations in polynomial time.

\begin{lemma}[Learning with a guard]\label{lem:learn}
Let $A\subseteq\Gamma$ be databases over $X$, let $\rho$ be a consistent set of
literals over $X$, and $C_\rho=\{\neg\ell:\ell\in\rho\}$. An $L$-step
$\mathrm{DBC}$ refutation of $A|_\rho$ over $X$, which may use the variables of
$\rho$, gives a $\mathrm{DBC}$ derivation over $X$ from $\Gamma$ to
$\Gamma\cup\{C_\rho\}$ with at most $L'(2|X|+9)(|\Gamma|+L'+2)^3$ steps, where
$L'=9|\Gamma|+2|\rho|+2L+6$.
\end{lemma}

\begin{proof}
Let $g\notin X$. Add $\neg g\vee C_\rho$ by BC on $\neg g$ and the clauses
$g\vee\ell$, $\ell\in\rho$, by BC on $g$. Add $\neg g\vee Q$ for $Q\in\Gamma$ and
$g\vee D$ for $D\in A|_\rho$ by RUP: under $g=0$ the literals of $\rho$ are true,
and $D$ is the restriction of a clause of $A$. Delete all other clauses and
replay the refutation on the clauses $g\vee D$. Every remaining clause contains
$g$ or $\neg g$, so a RUP check sets $g=0$, and a blocking check against a
clause $\neg g\vee Q$ gives a tautology, also when the pivot is a variable of
$\rho$. The replay ends with the unit $g$, from which $C_\rho$ and the clauses of
$\Gamma$ follow by RUP; delete the rest. This takes at most $L'$ steps over
$X\cup\{g\}$, and Theorem~\ref{thm:elim-fresh}, for the fixed name $g$, which is
absent at both ends, gives the derivation over $X$.
\end{proof}

\fewext*

\begin{proof}
Name the extension variables by a set $Z$ of $k$ recycled names. The derivation
is then a $\mathrm{DBC}$ derivation over $X\cup Z$ in which every blocked clause
is blocked on its literal over $Z$; resolution and weakening are RUP steps. Let
$T$ be a set of $\max(0,k-w)$ variables outside $\vars(D)$. For an assignment
$\sigma$ of $T$ put $\rho=\neg D\cup\sigma$, which assigns at least $k$
variables. Restricting the derivation by $\rho$ gives a derivation from
$A|_\rho$ of $D|_\rho=\bot$: a RUP step stays RUP or disappears, a clause blocked
on a literal over $Z$ stays blocked, as a complementary pair over a variable of
$\rho$ would satisfy one of its two clauses, and a deletion stays a deletion.
The variables of $\rho$ do not occur in $A|_\rho$; exchanging the names of $Z$
for some of them gives a refutation of $A|_\rho$ over $X$. By
Lemma~\ref{lem:learn} each $C_\rho=D\vee C_\sigma$ is learned, and these clauses
are merged by RUP along the tree of assignments of $T$, each pair being deleted
after use.
\end{proof}

The costs of successive original clauses add: if an extended resolution
refutation passes through original clauses $D_1,\dots,D_m=\bot$, each derived
from $F$ and earlier ones with $k_i$ live extension variables, the
$\mathrm{DBC}^-$ refutation has $\sum_i2^{\max(0,k_i-|D_i|)}$ times a polynomial
number of steps. Theorem~\ref{thm:few-ext} complements
Theorem~\ref{thm:main-skolem}, which allows linearly many live extension
variables on sparse formulas of bounded width.

\livenames*

\begin{proof}
(2) Rename the names into $X$ and a set $E$ of $e$ further names while they are
in use. A permutation of the names maps the current database into $X\cup E$; at
a step it is changed only on the new names of the clause, which are sent to
unused elements of $X\cup E$, and there are enough of them since at most $n+e$
names are in use. Renaming preserves RUP, blocking and deletion, and $F$ is
renamed by the identity. Theorem~\ref{thm:elim-fresh}, applied to the names of
$E$ in turn, gives the bound.
(1) For an assignment $\sigma$ of $T$, restricting by $\rho=\neg D\cup\sigma$ as
in the proof of Theorem~\ref{thm:few-ext} gives a derivation from $A|_\rho$ to a
database containing $\bot$. Rename it as in (2), with the identity on
$A|_\rho$, eliminate $E$, learn $C_\rho$ by Lemma~\ref{lem:learn}, and merge
along the tree of assignments of $T$.
(3) Now $\rho$ assigns every variable of $X$, so every clause of $A|_\rho$ is
empty. The restricted derivation reaches $\bot$, so by soundness $A|_\rho$ is
unsatisfiable, hence contains $\bot$, and $C_\rho$ is learned from the empty
refutation.
\end{proof}

In Theorem~\ref{thm:few-ext} a step restricted by $\rho$ uses at most
$n-|\rho|+k$ names, so $|T|=\max(0,k-w)$ suffices with $e=0$; by~(3) the exponent
there can be taken to be $\min(n-w,\max(0,k-w))$. Steps with more than $n$
names can also be paid for by branching when they use many original variables.

\begin{corollary}[Overfull steps]\label{cor:overflow}
Let $c\ge1$ and $r\ge0$. If an $S$-step refutation of $F$ as in
Theorem~\ref{thm:live-names} uses at most $n+r$ names at every step, and at least
$n/c$ variables of $X$ at every step that uses more than $n$ names, then $F$ has
a $\mathrm{DBC}^-$ refutation with at most $2^K\operatorname{poly}(n+|F|+S+K)$
steps, $K=8c^2(r+\log_2S+1)$. For constant $c$ and $r=O(\log(n+|F|+S))$ this is
polynomial.
\end{corollary}

\begin{proof}
Let $O_t\subseteq X$ be the original names of an overfull step $t$ and $d_t\le r$
its excess. By Theorem~\ref{thm:live-names}(1) with $e=0$, it suffices to find
$T\subseteq X$ with $|O_t\cap T|\ge d_t$ for every overfull $t$. Choose $T$
greedily for the potential $P(T)=\sum_t2^{d_t-|O_t\cap T|}\le S\,2^r$. While
$2c|T|\le n$, every $O_t\setminus T$ has at least $n/(2c)$ elements, so by
averaging some $x\in X\setminus T$ lies in sets carrying at least $P(T)/(2c)$
of the potential, and adding $x$ multiplies $P$ by at most $1-1/(4c)$. As
$(1-1/(4c))^{4c}\le e^{-1}<1/2$, after $m=4c(r+\lfloor\log_2S\rfloor+1)$
choices $P(T)<1$, so every term is below $1$. If $n<2cm$, take $T=X$ and use
Theorem~\ref{thm:live-names}(3).
\end{proof}

\paragraph*{Details of \cref{ex:cook}.}
Cook's extended resolution refutation~\cite{coo76} of $\mathrm{PHP}^{m+1}_m$,
with variables $p_{ij}$, $i\le m+1$, $j\le m$, and $n=m(m+1)$, derives
$\mathrm{PHP}^m_{m-1}$ for $q_{ij}\leftrightarrow p_{ij}\vee(p_{im}\wedge
p_{m+1,j})$, $i\le m$, $j<m$, and repeats. It keeps $\Theta(n)$ extension
variables live, so Theorem~\ref{thm:few-ext} gives only $2^{\Theta(n)}$. Scheduled
column by column it never uses more than $n+1$ names: for each $j<m$ and then
each $i\le m$, add the clauses $\neg q_{ij}\vee p_{ij}\vee p_{im}$ and
$\neg q_{ij}\vee p_{ij}\vee p_{m+1,j}$, blocked on $\neg q_{ij}$, and
$q_{ij}\vee\neg p_{ij}$ and $q_{ij}\vee\neg p_{im}\vee\neg p_{m+1,j}$, blocked
on $q_{ij}$; derive by RUP $\neg q_{ij}\vee\neg p_{i'j}$ and $\neg q_{ij}\vee\neg
p_{i'm}\vee\neg p_{m+1,j}$ for $i<i'\le m$, and $\neg q_{i'j}\vee\neg q_{ij}$ for
$i'<i$; replace $p_{ij}$ by $q_{ij}$ in the clause of pigeon $i$; and delete every
clause containing $p_{ij}$. At the end of the level derive
$\bigvee_{j<m}q_{ij}$ by RUP and delete the clauses containing $p_{im}$ or
$p_{m+1,j}$. At any time each position $(i,j)$, $j<m$, carries $p_{ij}$ or
$q_{ij}$, both only for the current one, and the $2m$ names $p_{im}$, $p_{m+1,j}$
remain until the end of the level. Eliminating $p_{m+1,m}$ by resolution at the
start of the level, that is, adding $\bigvee_{j<m}p_{m+1,j}\vee\neg p_{im}$ by RUP
for $i\le m$ and deleting the clauses containing $p_{m+1,m}$, brings the count
down to $n$; the end of the level uses these clauses instead. Every blocked clause is blocked on a new
variable, so this is an extended resolution refutation, and by
Theorem~\ref{thm:live-names}(2) with $e=0$ it is a $\mathrm{DBC}^-$ refutation of
$\mathrm{PHP}^{m+1}_m$ up to renaming, with at most
$2m(3m^3+5m^2+2m)+|\mathrm{PHP}^{m+1}_m|$ steps. Lean verifies the schedule, with
this elimination at the start of every level, the count of names and the
bound.

% ==============================================================================
\section{Skolem-projected Davis--Putnam freeing and bounded-space \texorpdfstring{$\mathrm{DER}$}{DER}}
\label{sec:skolem}

By Theorem~\ref{thm:main-collapse}, proving superpolynomial lower bounds for
$\mathrm{DSR}^-$ is equivalent to proving superpolynomial lower bounds for
$\mathrm{DBC}^-$. We now show that on every linear-size bounded-width CNF,
$\mathrm{DBC}^-$ polynomially simulates bounded-width deletion extended
resolution ($\mathrm{DER}$) of linear live extension space, and consequently
Frege proofs of linear live subformula space; Subsection~\ref{subsec:local-pool}
extends both simulations to dense and unbounded-width inputs with a local
variable pool.

\subsection{Freeing linearly many variables without maximum-degree bounds}

\begin{lemma}[Low-degree co-occurrence-independent set]\label{lem:low-deg-indep}
Fix an integer $w\ge 2$ and a real constant $c_1>0$, and set
$d_0=\lfloor 2wc_1\rfloor$ and $\varepsilon_0=\bigl(2(1+d_0(w-1))\bigr)^{-1}$.
Let $F$ be an unsatisfiable $w$-CNF on variable set $V$ ($|V|=n$) with
$m\le c_1 n$ clauses. In polynomial time one can find a subset $U\subseteq V$
such that:
\begin{enumerate}
\item $|U|\ge\frac{\lceil n/2\rceil}{1+d_0(w-1)}\ge \varepsilon_0 n$;
\item every $v\in U$ occurs in at most $d_0$ clauses of $F$;
\item no clause of $F$ contains two distinct variables of $U$.
\end{enumerate}
Adding by RUP all nontautological Davis--Putnam resolvents on $U$ requires at
most $(d_0^2/4)|U|=O_{w,c_1}(n)$ clauses of width at most $2w-2$, and deleting
in one batch all clauses of $F$ meeting $U$ leaves an unsatisfiable
$(2w-2)$-CNF $F'$ on $V\setminus U$ with every variable of $U$ completely
absent.
\end{lemma}

\begin{proof}
Since each clause of $F$ has width at most $w$,
$\sum_{v\in V}\deg_F(v)\le wm\le wc_1 n$. Strictly fewer than $n/2$ variables
can have degree exceeding $2wc_1$, so
$V_{\mathrm{low}}=\{v\in V:\deg_F(v)\le d_0\}$ satisfies
$|V_{\mathrm{low}}|\ge\lceil n/2\rceil$. Form the graph $G_{\mathrm{low}}$ on
vertex set $V_{\mathrm{low}}$ joining $u\ne v$ whenever some clause of $F$
contains both $u$ and $v$. Each $v\in V_{\mathrm{low}}$ belongs to at most
$d_0$ clauses, and each such clause contains at most $w-1$ other vertices of
$V_{\mathrm{low}}$ (regardless of any vertices outside $V_{\mathrm{low}}$ in
that clause), so $G_{\mathrm{low}}$ has maximum degree at most $d_0(w-1)$.
Repeatedly selecting a vertex of $V_{\mathrm{low}}$ and removing it together
with its $G_{\mathrm{low}}$-neighbors yields an independent set
$U\subseteq V_{\mathrm{low}}$ of size at least
$\lceil n/2\rceil/(1+d_0(w-1))\ge \varepsilon_0 n$ satisfying~(1)--(3).

For each $v\in U$, let $\mathcal{P}_v=\{C_i:C_i\vee v\in F\}$ and
$\mathcal{N}_v=\{D_l:D_l\vee\neg v\in F\}$. By~(2) and~(3),
$|\mathcal{P}_v|+|\mathcal{N}_v|\le d_0$, hence
$|\mathcal{P}_v||\mathcal{N}_v|\le d_0^2/4$, and
$\vars(C_i),\vars(D_l)\subseteq V\setminus U$. Adding every nontautological
resolvent $C_i\vee D_l$ by RUP and deleting all clauses of $F$ meeting $U$
produces $F'$ on $V\setminus U$. Any assignment $\beta$ on $V\setminus U$
satisfying $F'$ would satisfy either all $C_i$ ($C_i\in\mathcal{P}_v$) or all
$D_l$ ($D_l\in\mathcal{N}_v$) for each $v\in U$ independently, extending to a
model of $F$; hence $F'$ is unsatisfiable.
\end{proof}

\subsection{Eliminating learned deletions via prefix labels}

To obtain the deletion-free second part of Theorem~\ref{thm:main-skolem}(1),
we include a self-contained proof of the prefix-label simulation
of~\cite[Lemma~4.2]{chi-xor}.

\begin{lemma}[Eliminating learned deletions]\label{lem:prefix-labels}
Let $\Gamma_{\mathrm{base}}$ be a clause database. Suppose a refutation starts
from $\Gamma_{\mathrm{base}}$, never deletes any clause of
$\Gamma_{\mathrm{base}}$, performs $s$ BC, RAT or RUP additions of maximum
width $W_0$, and deletes learned clauses in $d$ batches before deriving $\bot$.
Given $d+1$ variables $g,t_1,\dots,t_d$ absent from $\Gamma_{\mathrm{base}}$
and from every clause of the refutation, there is a deletion-free RAT and RUP
(hence SPR and RUP) refutation of $\Gamma_{\mathrm{base}}$ over the proof's
variables together with $\{g,t_1,\dots,t_d\}$, using at most $2s+3d+2$
additions of maximum width at most $W_0+3$.
\end{lemma}

\begin{proof}
For $d=0$ no simulation is needed. Assume $d\ge 1$, truncate at the first
addition of $\bot$, merge consecutive deletions into $d$ batches, skip
additions of clauses already active, and number the addition-only stages
$0,1,\dots,d$. Write $t_0=1$ and $t_{d+1}=0$ as constants; stage $i$
($0\le i\le d$) corresponds to the prefix assignment $t_1=\dots=t_i=1$,
$t_{i+1}=\dots=t_d=0$.

First add the order clauses $\neg g\vee\neg t_{j+1}\vee t_j$ ($1\le j<d$) by
BC on $\neg g$. For each learned clause addition $Q$ in the source proof, the
set of stages $j\ge 1$ at whose start that occurrence of $Q$ remains active is
a (possibly empty) interval $[a,b]$ with $1\le a\le b\le d$; whenever
nonempty, add the interval clause $\neg g\vee\neg t_a\vee t_{b+1}\vee Q$ by BC
on $\neg g$. Next add the switch clauses $g\vee\neg t_j$ ($1\le j\le d$) by BC
on $\neg t_j$ (every earlier clause containing $+t_j$ also contains $\neg g$).
Now add the unit $\{g\}$ by RAT on $g$: every opposing clause contains some
$\neg t_j$ ($1\le j\le d$), and falsifying its resolvent with $\{g\}$ sets
$t_j=1$, which together with the opposing clause propagates $\neg g$ and
conflicts with $g\vee\neg t_j$.

For stage $i=0,1,\dots,d$ in order:
\begin{itemize}
\item For each source addition $C$ in stage $i$, add
$C^{(i)}=\neg t_i\vee t_{i+1}\vee C$. Under $\alpha_{\neg t_i\vee t_{i+1}}$
together with $\{g\}$ and the already installed units $\{t_1,\dots,t_i\}$ and
order clauses, unit propagation fixes $g=1$, $t_1=\dots=t_i=1$ and
$t_{i+1}=\dots=t_d=0$. Under this prefix word, the simplified interval clauses
and stage-$i$ clauses together with $\Gamma_{\mathrm{base}}$ equal the exact
current source database; hence a RUP addition passes RUP, and a BC or RAT
addition on pivot $\ell\in C$ passes RAT on $\ell$ (any opposing clause whose
label part is not falsified by the stage-$i$ prefix word immediately conflicts
under $\alpha_{C^{(i)}}$).
\item If $i<d$, advance to stage $i+1$ by adding the unit $\{t_{i+1}\}$ via
RAT on $t_{i+1}$: opposing order clauses contain the already asserted unit
$t_i$, opposing switch clauses contain $g$, no earlier execution clause
contains $\neg t_{i+1}$, and the remaining opposing clauses are interval
clauses with $a=i+1$. Falsifying the resolvent of $\{t_{i+1}\}$ with
$\neg g\vee\neg t_{i+1}\vee t_{b+1}\vee Q$ assumes $\alpha_Q$ and
$t_{b+1}=0$, while the interval clause forces $t_{i+1}=0$; the installed units
and order clauses then fix the stage-$i$ prefix word, where $Q$ is already
active at the end of stage $i$, yielding a propagation conflict.
\end{itemize}
At the end of stage $d$, $C=\bot$ produces $C^{(d)}=\{\neg t_d\}$, which
resolves with $\{t_d\}$ to give $\bot$ by RUP. By
Lemma~\ref{lem:basic-props}(3), every RAT addition is also a standard SPR
addition.
\end{proof}

\subsection{Skolem conjunctions and bounded-space \texorpdfstring{$\mathrm{DER}$}{DER} and Frege}

Fix an integer $W\ge1$. For an input CNF $F$ on the original variable set
$V$, a \emph{width-$W$ deletion extended resolution} ($\mathrm{DER}$)
refutation of $F$ is a sequence of clause databases from $F$ to a database
containing $\bot$ in which every clause of $F$ remains present and each step
is one of the following.
\begin{enumerate}
\item \emph{Extension.} For a variable $z\notin V$ that does not occur in the
current database, add a block $\mathcal B$ of at most $2^W$ clauses of width
at most $W$ that is a \emph{conservative extension in $z$}: every assignment
can be changed at $z$ so that it satisfies $\mathcal B$. The canonical clauses
of a gate $z\leftrightarrow\Phi$ with $z\notin\vars(\Phi)$ form such a block;
for ordinary extended resolution $\Phi$ is a conjunction of two literals.
\item \emph{Resolution or weakening.} Add a nontautological clause of width at
most $W$ that contains an active clause or a resolvent of two active clauses.
\item \emph{Deletion.} Delete an active clause outside $F$.
\end{enumerate}
The \emph{live extension variables} of a database are its variables outside
$V$; the budget is at most $e$ if every database of the derivation has at most
$e$ of them. Every step preserves satisfiability, so $\mathrm{DER}$ is sound.
The length $S$ counts steps; a block is one step.

\begin{proof}[Proof of Theorem~\ref{thm:main-skolem}, Part~(1)]
Write $A=1+d_0(w-1)$, so that $\varepsilon_0=1/(2A)$ and $e+2\le\varepsilon_0 n$.

\paragraph*{Preprocessing.}
Lemma~\ref{lem:low-deg-indep} gives $U$ with $|U|\ge\varepsilon_0n\ge e+2$.
Choose guard variables $g_1\ne g_2$ in $U$, and put $G^+=g_1\vee g_2$ and
$U_{\mathrm{pool}}=U\setminus\{g_1,g_2\}$, so that $|U_{\mathrm{pool}}|\ge e$.
Add the Davis--Putnam resolvents on $U$ by RUP, delete the clauses of $F$
meeting $U$ in one batch, which leaves $F'$, and add the units $\neg g_1$ and
$\neg g_2$ by BC (vacuously, as $g_1,g_2$ no longer occur). This takes at most
$nd_0^2/4+m+2$ steps. Every clause added or deleted later contains $G^+$, hence
two variables of $U$; by Lemma~\ref{lem:low-deg-indep}(3) it is not a clause
of $F$. So input clauses are deleted only in the initial batch.

\paragraph*{Skolem projection and representations.}
For $v\in U$ let $\psi_v=\bigwedge\{D: D\vee\neg v\in F\}$, where the empty
conjunction is $1$. Then $\vars(\psi_v)\subseteq V\setminus U$ and
$|\vars(\psi_v)|\le s_0$. Let $\Gamma$ be a source database,
$Z=\vars(\Gamma)\setminus V$ its live extension variables, and
$\mu:Z\to U_{\mathrm{pool}}$ an injection. A target assignment $\alpha$ induces
the source assignment $\alpha^\mu$ with $\alpha^\mu(v)=\psi_v(\alpha)$ for
$v\in U$, $\alpha^\mu(x)=\alpha(x)$ for $x\in V\setminus U$, and
$\alpha^\mu(z)=\alpha(\mu(z))$ for $z\in Z$. The value of a source clause $Q$
at $\alpha^\mu$ depends only on the restriction of $\alpha$ to the scope
\[
 S_\mu(Q)=\bigl(\vars(Q)\cap(V\setminus U)\bigr)\cup
   \bigcup_{v\in\vars(Q)\cap U}\vars(\psi_v)\cup\mu\bigl(\vars(Q)\cap Z\bigr),
\]
which has at most $|Q|s_0$ variables. For an assignment $\alpha$ of a set $S$
of variables, let $B_\alpha$ be the clause over $S$ falsified exactly by
$\alpha$, and put
\[
 \mathcal R_\mu(Q)=\bigl\{G^+\vee B_\alpha:\ \alpha\in\{0,1\}^{S_\mu(Q)},\
   Q(\alpha^\mu)=0\bigr\},
\]
and
\[
 P(\Gamma,\mu)=F'\cup\{\neg g_1,\neg g_2\}\cup
   \bigcup_{Q\in\Gamma\setminus F}\mathcal R_\mu(Q).
\]
After every simulated source step, the target database is exactly
$P(\Gamma,\mu)$ for the current source database $\Gamma$. In particular, a
slot in $U_{\mathrm{pool}}\setminus\mu(Z)$ does not occur in it.

\emph{Leaves.} Let $Q\in\Gamma$, let $T\supseteq S_\mu(Q)$, and let $\alpha$
be an assignment of $T$ with $Q(\alpha^\mu)=0$. Then $G^+\vee B_\alpha$
contains a clause of $P(\Gamma,\mu)$. For $Q\notin F$ the clause
$G^+\vee B_{\alpha|S_\mu(Q)}\in\mathcal R_\mu(Q)$ is one. For $Q\in F$, the
clause $Q$ has at most one variable in $U$. If it has none, then $Q\in F'$ and
$Q\subseteq B_\alpha$. If $Q=B\vee\neg v$, then $\alpha^\mu(v)=1$, so $\alpha$
satisfies the conjunct $B$ of $\psi_v$ and $Q(\alpha^\mu)=1$, which is
impossible. If $Q=A\vee v$, then $\alpha$ falsifies $A$ and some conjunct $D$
of $\psi_v$; the resolvent $A\vee D$ is falsified by $\alpha$, hence
nontautological, so $A\vee D\in F'$ and $A\vee D\subseteq B_\alpha$. Thus the
representations of input clauses need not be stored.

\paragraph*{Extension steps.}
Let the source add a block $\mathcal B$ for $z$. Extend $\mu$ injectively to
the new variables by unallocated slots, which exist by the budget, and write
$\tilde z=\mu(z)$. Every $D\in\mathcal B$ contains $z$, since otherwise an
assignment falsifying $D$ falsifies $\mathcal B$ for both values of $z$. Hence
$\tilde z\in S_\mu(D)$, and every clause of $\mathcal R_\mu(D)$ has a
$\tilde z$-literal. Add all clauses of
$\bigcup_{D\in\mathcal B}\mathcal R_\mu(D)$ by BC on their $\tilde z$-literals.
As $\tilde z$ does not occur in $P(\Gamma,\mu)$, it suffices to check pairs
$G^+\vee B_\alpha\in\mathcal R_\mu(D)$ and
$G^+\vee B_{\alpha'}\in\mathcal R_\mu(D')$ with
$\alpha(\tilde z)\ne\alpha'(\tilde z)$. If their resolvent were not a
tautology, $\alpha$ and $\alpha'$ would agree on all other common variables.
Let $\gamma$ agree with $\alpha$ on $S_\mu(D)$ and with $\alpha'$ elsewhere,
and let $\gamma'$ be $\gamma$ with $\tilde z$ flipped. Then $\gamma^\mu$
falsifies $D$, $\gamma'^\mu$ falsifies $D'$, and, since $\mu$ is injective,
$\gamma^\mu$ and $\gamma'^\mu$ differ only at $z$. So both values of $z$
falsify $\mathcal B$ at $\gamma^\mu$, contradicting conservativity. The step
makes at most $|\mathcal B|\,2^{Ws_0}\le 2^{W(s_0+1)}$ BC additions, deletes
nothing, and reaches $P(\Gamma\cup\mathcal B,\mu)$. No truth-table clauses are
needed.

\paragraph*{Resolution and weakening.}
Let the source add $Q$ from premises $P_1,P_2\in\Gamma$ ($P_1=P_2$ for a
weakening), and extend $\mu$ to the new variables as above. Every assignment
that falsifies $Q$ falsifies $P_1$ or $P_2$. Put
$T=S_\mu(Q)\cup S_\mu(P_1)\cup S_\mu(P_2)$. Since
$\vars(P_1)\cup\vars(P_2)\subseteq\vars(Q)\cup\{x\}$ for the pivot $x$, we
have $|T|\le(W+1)s_0$. Let $G^+\vee B_\alpha\in\mathcal R_\mu(Q)$. For every
extension $\beta$ of $\alpha$ to $T$, $\beta^\mu$ falsifies $Q$ and hence a
premise, so $G^+\vee B_\beta$ contains a clause of $P(\Gamma,\mu)$ by the leaf
property. Complete binary branching on $T\setminus S_\mu(Q)$, adding each inner
node of the branching tree by RUP from its two children, derives
$G^+\vee B_\alpha$ with fewer than $2^{|T\setminus S_\mu(Q)|+1}$ additions.
Over all of $\mathcal R_\mu(Q)$ this makes fewer than $2^{|T|+1}$ additions of
width at most $|T|+2$. Deleting the added clauses outside $\mathcal R_\mu(Q)$
then gives $P(\Gamma\cup\{Q\},\mu)$.

\paragraph*{Deletions.}
When the source deletes $Q\notin F$, delete the clauses of
$P(\Gamma,\mu)\setminus P(\Gamma\setminus\{Q\},\mu)\subseteq\mathcal R_\mu(Q)$.
The slot of a variable that leaves $Z$ becomes free; it no longer occurs in the
database.

\paragraph*{Conclusion.}
When the source derives $\bot\notin F$, the representation of $\bot$ is
$\{G^+\}$, and $\bot$ follows by RUP from $G^+$ and the guard units; if
$\bot\in F$, then $\bot\in F'$. Each source step costs at most
$2^{(W+1)(s_0+1)+2}$ steps of width at most $(W+1)s_0+2$, which gives the
stated bounds. The representations and branching certificates are computed in
time $\mathrm{poly}(|F|+|\Pi|)\cdot 2^{O_{w,c_1}(W)}$.

\paragraph*{Preserving the number of deletion batches.}
Suppose the source has $d_{\mathrm{del}}$ deletion batches and
$e+d_{\mathrm{del}}+3\le\varepsilon_0 n$. Reserve $d_{\mathrm{del}}+1$ slots
for the label variables of Lemma~\ref{lem:prefix-labels}, and defer the
deletions after resolution steps to the next source deletion batch. Within an
addition-only source stage $Z$ only grows, and every retained clause uses only
original variables outside $U$, the guards and slots of live variables.
Newly allocated slots therefore remain absent, so the BC steps of extensions
stay valid, and RUP steps are monotone. At a source deletion batch, delete in
one target batch every clause outside $P(\Gamma,\mu)$. This gives a
refutation of $F'\cup\{\neg g_1,\neg g_2\}$ with $d_{\mathrm{del}}$ deletion
batches and the same bounds, which never deletes a clause of that database.
Lemma~\ref{lem:prefix-labels} with the reserved names removes the deletions.
Prepending the preprocessing gives the claimed $\mathrm{DRAT}^-$ refutation,
which is also a $\mathrm{DSPR}^-$ refutation by
Lemma~\ref{lem:basic-props}(3).
\end{proof}

\begin{proof}[Proof of Theorem~\ref{thm:main-skolem}, Part~(2)]
A Frege system has finitely many sound schematic rules over a finite set of
connectives; completeness is not used. A step loads an encoding of an input
clause (a formula of bounded size implied by that clause), applies a rule to
formulas of the configuration, or deletes a formula. If the refutation uses
atoms outside $V$, first substitute a fixed original atom for them; this
preserves the refutation and cannot increase its size or the number of
non-atomic subformulas. We build a width-$W$ $\mathrm{DER}$ refutation with
budget $h=\varepsilon_0 n-2$, where $W=W_{w,\mathcal F}$ bounds the arities
plus one, the number of schematic subformulas of each rule, and the size of a
loaded formula plus $w$; Part~(1) then gives the claim.

For a non-atomic formula $\varphi=c(\varphi_1,\dots,\varphi_k)$ let $z_\varphi$
be an extension variable, and let $r_\psi$ be the atom $\psi$ if $\psi$ is
atomic and $z_\psi$ otherwise. The canonical clauses of
$z_\varphi\leftrightarrow c(r_{\varphi_1},\dots,r_{\varphi_k})$ form a
conservative extension in $z_\varphi$ of width $k+1$. After each Frege step the
$\mathrm{DER}$ database consists of $F$, the definitions of all non-atomic
subformulas of the configuration, and the units $\{r_\psi\}$ of its formulas.
Its extension variables are exactly the $z_\varphi$ of these subformulas, so
the budget is respected.

To add a formula $\psi$ by a rule, first add the definitions of its new
non-atomic subformulas, smallest first; each $z_\varphi$ is then absent from
the database. Then derive $\{r_\psi\}$ by complete binary branching over the
representatives of the instances of the rule's schematic subformulas, at most
$W$ variables. An assignment of them that falsifies $r_\psi$ and satisfies the
definitions and the premise units would assign to the metavariables values
satisfying the premises and falsifying the conclusion, contrary to soundness;
so every leaf contains a falsified clause of the database. Finally delete the
branching clauses. A load is the same, with the clause it is implied by among
the leaves and its variables added to the branching set. A deletion deletes
every clause no longer needed; input clauses are never deleted. At the end,
branching over the representatives of the subformulas of the derived
unsatisfiable formula refutes its unit and definitions. A step writing a
formula of size $\ell$ costs $O(2^W\ell)$ $\mathrm{DER}$ steps, deletions are
charged to the additions they undo, and the result has $O_{\mathcal F}(m+S)$
steps.
\end{proof}

\begin{remark}[Role of bounded width in Skolem projection]\label{rem:width-role}
The width bound $W$ in Theorem~\ref{thm:main-skolem}(1) bounds the scope of each
substituted clause by $Ws_0$, and therefore the size of its representation by
$2^{Ws_0}$. Expanding a clause after formula substitution can be exponential in
either polarity: with disjoint variables and $\psi_{v_i}=a_i\wedge b_i$, the
all-positive clause $v_1\vee\cdots\vee v_k$ becomes
$\bigvee_{i=1}^k(a_i\wedge b_i)$, and every CNF over $\{a_i,b_i\}_{i\le k}$
equivalent to it has at least $2^k$ clauses. Indeed, the $2^k$ assignments with
exactly one true variable in each pair falsify it, and a clause falsified by two
of them is falsified by their coordinatewise disjunction, which satisfies it.

In the Frege translation the $\mathrm{DER}$ width is a constant
$W_{w,\mathcal F}$, so Part~(1) applies. If a guarded $\mathrm{DSR}$ refutation
of the Davis--Putnam-reduced formula $F'$ over $V\setminus U$, with $S$ steps and
clause space $s$, keeps at most $|U|$ names outside $V\setminus U$ active at any
time, no Skolem expansion is needed: renaming the active outside names into the
freed pool $U$ and applying Theorem~\ref{thm:main-collapse} over $V$ gives a
$\mathrm{DRAT}^-$ refutation of $F$ with at most $|F'|+m+100S(n+1)(s+1)^2$
steps, without any width bound on the source refutation.
\end{remark}

\subsection{Local-pool simulation on dense and unbounded-width formulas}
\label{subsec:local-pool}

The proofs of Theorems~\ref{thm:main-skolem}(1) and~\ref{thm:main-stream} use
the sparsity and the width of $F$ only to find the set $U$ of
Lemma~\ref{lem:low-deg-indep} and to bound the clauses that meet it. Given such
a set, no other condition on the input is needed, and every CNF $F_1\supseteq
F$ that respects $U$ can be refuted in the same way.

\begin{theorem}[Local-pool Skolem--DP simulation]\label{thm:local-pool-skolem}
Let $F\subseteq F_1$ be CNFs on variable sets $V\subseteq V_1$, with $F$
unsatisfiable, and let $U\subseteq V$ satisfy:
\begin{enumerate}
\item[(a)] no clause of $F_1$ contains two distinct variables of $U$;
\item[(b)] every $v\in U$ occurs in at most $d_0$ clauses of $F$, every clause
of $F$ meeting $U$ has width at most $w_{\mathrm{loc}}\ge2$, and every clause of
$F$ containing $\neg v$ for some $v\in U$ has width at most $w_N$.
\end{enumerate}
Put $s_0=\max\{1,d_0(w_N-1)\}$; the Skolem function of $v\in U$ is the
conjunction of the clauses $D$ with $D\vee\neg v\in F$, so only their width
enters. The clauses of $F$ disjoint from $U$ and the clauses of
$F_1\setminus F$ may have any width and number.
\begin{enumerate}
\item For every integer $W\ge1$, an $S$-step width-$W$ $\mathrm{DER}$
refutation of $F$ with at most $|U|-2$ live extension variables translates in
time $\mathrm{poly}(|F_1|+S)\cdot2^{O_{s_0}(W)}$ into a $\mathrm{DBC}^-$
refutation of $F_1$ over $V_1$ with at most
\[
  \tfrac14|U|d_0^2+|F_1|+3+S\cdot2^{(W+1)(s_0+1)+2}
\]
steps, all of width at most $\max\{2w_{\mathrm{loc}}-2,(W+1)s_0+2\}$, that
deletes input clauses only in one initial batch.
\item If $|U|\ge4$, Theorem~\ref{thm:main-stream} holds for $F_1$ with
$w_{\mathrm{loc}}$, $\tfrac14|U|d_0^2$ and $|F_1|$ in place of $w$,
$\tfrac14nd_0^2$ and $m$, where $n=|V|$, and with any block size $B\ge1$ such
that $4kbs_{\mathrm{cfg}}n\le B|U|$.
\item Let $\mathcal F$ be a Frege system with a schematic binary disjunction
$\mathrm{Or}(\chi_1,\chi_2)$. Suppose an $\mathcal F$-refutation of $F$ with
formula deletion, of symbol size $S$, loads the clauses meeting $U$ as
bounded-size formulas implied by them and every other clause
$\ell_1\vee\dots\vee\ell_r$ of $F$ as a disjunction tree of $\mathrm{Or}$ over
$\ell_1,\dots,\ell_r$, ends with a contradiction of bounded size, and keeps at
most $|U|-2$ distinct non-atomic subformulas in every configuration. Then $F_1$
has a $\mathrm{DBC}^-$ refutation, constructible in polynomial time, with
$|F_1|+O_{d_0,w_{\mathrm{loc}},\mathcal F}(S+|U|)$ steps of width
$O_{d_0,w_{\mathrm{loc}},\mathcal F}(1)$ that deletes input clauses only in
one initial batch.
\end{enumerate}
\end{theorem}

\begin{proof}
(1) and~(2). The proofs of Theorems~\ref{thm:main-skolem}(1)
and~\ref{thm:main-stream} go through with the given set $U$; the formal proof
uses exactly the hypotheses (a) and~(b). The clauses of $F_1\setminus F$ are
deleted in the initial batch together with the clauses of $F$ meeting $U$;
the clauses $F'$ of $F$ disjoint from $U$ stay. By~(a), no clause of $F_1$
contains the guard $G^+=g_1\vee g_2$, where $g_1\ne g_2$ are in $U$, so no
input clause is deleted later. In~(2) the budget~\eqref{eq:stream-budget}
becomes $s_{\mathrm{cfg}}kbN\le2s_{\mathrm{cfg}}kbn/B\le|U|/2\le|U|-2$, and if
$n<B$ complete branching on $V$ takes at most $2^{B+1}$ steps.

(3) Maintain the invariant database $P(\Gamma,\mu)$ of the proof of
Theorem~\ref{thm:main-skolem}(1) for the $\mathrm{DER}$ database $\Gamma$ of
the proof of Part~(2) there: the definitions of the non-atomic subformulas of
the current configuration and the units $\{r_\psi\}$ of its formulas. Rule
applications, deletions, loads of clauses meeting $U$ and the final
contradiction are simulated by $\mathrm{DER}$ steps of constant width as there,
using~(1). It remains to load a clause $Q=\ell_1\vee\dots\vee\ell_r\in F'$ as
a disjunction tree $\varphi_Q$. If $Q=\bot$, then $\bot\in F'$; if
$\varphi_Q=\ell_1$, the clause $G^+\vee\ell_1$ is RUP. Otherwise install the
guarded representations of the gate blocks of the new non-atomic subformulas
of $\varphi_Q$, smallest first, by BC as in~(1). As $\vars(Q)\cap U=\emptyset$,
every subformula $\chi$ of $\varphi_Q$ is represented by a single literal
$\tilde r_\chi$. For each of the $r-1$ nodes $\psi=\mathrm{Or}(\chi_1,\chi_2)$
of $\varphi_Q$, branching over the boundedly many representatives of that
instance derives $G^+\vee\neg\tilde r_{\chi_1}\vee\tilde r_\psi$ and
$G^+\vee\neg\tilde r_{\chi_2}\vee\tilde r_\psi$ in $O_{\mathcal F}(1)$ RUP
steps. Then $G^+\vee\tilde r_{\varphi_Q}$ is RUP: falsifying it, unit
propagation along these clauses falsifies every node of the tree and finally
$\ell_1,\dots,\ell_r$, which falsifies $Q\in F'$. Deleting the $2(r-1)$
temporary clauses restores the invariant after $O_{\mathcal F}(r)$ steps.
\end{proof}

Combining Theorem~\ref{thm:main-skolem}(2) with heavy-first pebbling of
proof trees simulates tree-like Frege refutations whose individual formulas
have sublinear subformula complexity. (By contrast, unrestricted tree-like Frege
simulates DAG Frege by taking conjunctions of entire configurations into single
lines of size $\Theta(S)$~\cite{kra95}.)

\begin{corollary}[Tree-like Frege with sublinear-subformula lines]\label{cor:tree-frege}
Fix an integer $w\ge 2$, a real $c_1>0$ and a Frege system $\mathcal F$ whose
rules have at most $r_{\max}\ge 2$ premises, and let $\varepsilon_0$ be as in
Theorem~\ref{thm:main-skolem}. Let $F$ be an unsatisfiable $w$-CNF on $n$
variables with $m\le c_1 n$ clauses. Every tree-like $\mathcal F$-refutation of
$F$ of symbol size $S$ and $T\le S$ proof-tree nodes, in which each formula has
at most $s_{\mathrm{sub}}$ distinct non-atomic subformulas with
\[
  \bigl((r_{\max}-1)\lfloor\log_2 T\rfloor+r_{\max}\bigr)\,s_{\mathrm{sub}}
  \le \varepsilon_0 n-2
\]
(in particular whenever $s_{\mathrm{sub}}\le c\,n/\log_2(S+2)$ for a sufficiently
small constant $c=c(w,c_1,\mathcal F)>0$), translates in polynomial time into a
$\mathrm{DBC}^-$ refutation of $F$ with $O_{w,c_1,\mathcal F}(S+n)$ steps and
one initial batch of input deletions.
\end{corollary}

\begin{proof}
Extend the heavy-first pebbling procedure $\mathrm{Eval}(v,\mathcal H)$ of
Lemma~\ref{lem:tree-pebble} to nodes $v$ with $p\le r_{\max}$ premise children
$u_1,\dots,u_p$ ordered so that $|T_{u_1}|\ge|T_{u_2}|\ge\dots\ge|T_{u_p}|\ge 1$.
For every $j\ge 2$ we have $|T_v|\ge 1+|T_{u_1}|+|T_{u_j}|>2|T_{u_j}|$, hence
$|T_{u_j}|\le\lfloor|T_v|/2\rfloor$. Evaluating $u_1,\dots,u_p$ in order while
protecting $\mathcal H\cup\{L(u_1),\dots,L(u_{j-1})\}$ during $\mathrm{Eval}(u_j,\cdot)$
maintains by induction at most
$|\mathcal H|+(r_{\max}-1)\lfloor\log_2|T_v|\rfloor+r_{\max}$ active formulas,
visits each node of $T$ once, and performs at most $T$ formula deletions. Each
active formula contributes at most $s_{\mathrm{sub}}$ distinct non-atomic
subformulas, so every configuration of the pebbled derivation has at most
$\varepsilon_0 n-2$ distinct non-atomic subformulas, and
Theorem~\ref{thm:main-skolem}(2) applies.
\end{proof}

% ==============================================================================
\section{Bundled simulation of streaming line systems}\label{sec:streaming}

We now combine the explicit-width simulation of Theorem~\ref{thm:main-skolem}(1)
with private state bits and dynamic programming over realizable states to prove
Theorem~\ref{thm:main-stream} and Corollaries~\ref{cor:stream-instances}
and~\ref{cor:tree-stream}, followed in Subsection~\ref{subsec:v10-streaming} by
parts~(2) and~(3) of Theorem~\ref{thm:v10-extensions}.

\subsection{Streaming line systems and tree pebbling}

\begin{definition}[Streaming line systems]\label{def:streaming}
Fix integers $b,k\ge 1$ and $w_0\ge 0$, a $w$-CNF $F$ on variables $V$, and an
order $x_1,\dots,x_n$ of $V$.
\begin{enumerate}
\item A \emph{streaming line} $L$ has $r_L\le k$ components. Component $j$ has
a start state $\iota_{L,j}$ and, for every variable $x$ and value $c\in\{0,1\}$,
a transition $\delta_{L,j}(x,\cdot,c)$ on the states $\{0,\dots,2^b-1\}$. Under
$\alpha\in\{0,1\}^V$ its states are $q_{L,j}(0)=\iota_{L,j}$ and
$q_{L,j}(i)=\delta_{L,j}(x_i,q_{L,j}(i-1),\alpha(x_i))$, and $L$ holds under
$\alpha$ if its acceptance condition holds for the final states
$(q_{L,j}(n))_{j\le r_L}$. The line $\bot$ has no components and rejects.
\item A \emph{streaming refutation} $\Pi$ of $F$ produces line sets
$\mathcal L_0=\emptyset,\mathcal L_1,\dots,\mathcal L_S$ with
$\bot\in\mathcal L_S$. Step $t<S$ adds a line $L$ with $F_L\models L$ for some
$F_L\subseteq F$ with $|\vars(F_L)|\le w_0$ (\emph{input axiom}), adds a line
$L_3$ with $L_1\wedge L_2\models L_3$ for some $L_1,L_2\in\mathcal L_t$
(\emph{semantic binary inference}), or deletes a line of $\mathcal L_t$. Its
\emph{configuration space} is $s_{\mathrm{cfg}}=\max_t|\mathcal L_t|$.
\end{enumerate}
\end{definition}

Semantic binary inference covers every sound rule with at most two premises.
The systems of Corollary~\ref{cor:stream-instances} are streaming systems.

\begin{definition}[Modular linear resolution $\mathrm{Res}(\mathrm{MOD}_p)_k$]\label{def:res-modp}
Fix $p\ge 2$. A \emph{mod-$p$ $k$-line} is a disjunction
$L=C\vee E_1\vee\dots\vee E_r$ of a clause $C$ and $r\le k$ equations
$E_j:\sum_{i=1}^n a_{j,i}x_i\equiv c_j\pmod p$ with
$a_{j,i},c_j\in\{0,\dots,p-1\}$, with no bound on the width of $C$ or the
number of nonzero coefficients; for $C=\bot$ and $r=0$ it is $\bot$.
$\mathrm{Res}(\mathrm{MOD}_p)_k$ with $w_0$-local input axioms is the system of
Definition~\ref{def:streaming}(2) with these lines. Only equations count
towards $k$: $\mathrm{Res}(\mathrm{MOD}_p)_0$ is resolution, and at $p=2$ these
are the lines of $\mathrm{Res}(\oplus)$ with at most $k$ non-literal equations.
\end{definition}

A mod-$p$ $k$-line is a streaming line with $b=b_p=\lceil\log_2 p\rceil$ and
$r+1$ components: the first records whether a true literal of $C$ has been
read, component $j+1$ keeps the partial sum
$\sum_{i'\le i}a_{j,i'}\alpha(x_{i'})\bmod p$, and the line accepts if the
first state is $1$ or some final sum equals $c_j$; without side clauses the
first component is omitted. Equations modulo different numbers at most $2^b$
are handled in the same way. Semantic binary inference subsumes every standard
rule of $\mathrm{Res}(\oplus)$, $\mathrm{Res}(\oplus)_k$ and
$\mathrm{Res}(\mathrm{MOD}_p)_k$~\cite{is20,egi24}. When
$w_0\ge w$, the direct translation of a clause of $F$ is an input axiom.

A \emph{cutting-planes line} $\sum_\ell a_\ell\ell\ge c$ has natural
coefficients on literals and \emph{degree} $c$; every integer inequality can be
written in this form. If $c<2^b$, it is a streaming line with one component
whose state after $x_1,\dots,x_i$ is the sum of the coefficients of the true
literals among them, capped at $c$; it accepts if the final state is $c$, and a
contradiction $0\ge c$ with $c\ge 1$ has no components. Addition,
multiplication by a positive integer, division by a positive integer with
rounding up (for lines with nonnegative coefficients on literals this is the
Chv{\'a}tal--Gomory rule), saturation and weakening are sound, hence semantic
binary inferences.

An \emph{ordered decision diagram} in the order $x_1,\dots,x_n$ whose edges go
from each level to the next and which has at most $2^b$ nodes per level is a
streaming line with one component; its state after $x_1,\dots,x_i$ is the node
reached. Conjunction, weakening and projection~\cite{akv04} are semantic binary
inferences.

Before proving Theorem~\ref{thm:main-stream}, we verify that every tree-like
refutation converts in linear time into a deletion refutation of logarithmic
configuration space with no node recomputation, even if identical lines occur
at multiple tree nodes.

\begin{lemma}[Heavy-first pebbling of proof trees]\label{lem:tree-pebble}
Any tree-like streaming refutation of $F$, whose proof tree $T$ has $S\ge 1$
nodes (leaves are input axioms, inner nodes are unary or binary semantic
inferences), transforms in deterministic linear time into a streaming
refutation of $F$ with at most $2S$ steps and configuration space
$s_{\mathrm{cfg}}\le\lfloor\log_2 S\rfloor+2$.
\end{lemma}

This is the argument behind the logarithmic space bound for tree-like
resolution of Esteban and Tor{\'a}n~\cite{et01}, written for arbitrary lines
and without recomputation of nodes.

\begin{proof}
For each node $v$ of $T$, write $L(v)$ for the line at $v$ and $|T_v|$ for the
number of nodes in the subtree rooted at $v$. Given a protected set
$\mathcal H$ of currently active lines, we define a recursive procedure
$\mathrm{Eval}(v,\mathcal H)$ that starts from active set $\mathcal H$, never
deletes any member of $\mathcal H$, ends at active set
$\mathcal H\cup\{L(v)\}$, visits each node of $T_v$ at most once, and maintains
active configuration size at most $|\mathcal H|+\lfloor\log_2|T_v|\rfloor+2$:
\begin{itemize}
\item If $L(v)\in\mathcal H$, do nothing ($\mathcal H\cup\{L(v)\}=\mathcal H$).
\item Otherwise, if $v$ is a leaf (input axiom), add $L(v)$ (peak size
$|\mathcal H|+1\le|\mathcal H|+\lfloor\log_2 1\rfloor+2$).
\item If $v$ has a single premise node $u$: if $L(u)=L(v)$, run
$\mathrm{Eval}(u,\mathcal H)$; else run $\mathrm{Eval}(u,\mathcal H)$ to reach
$\mathcal H\cup\{L(u)\}$, infer $L(v)$ from $L(u)$ (active size at most
$|\mathcal H|+2$), and delete $L(u)$ if $L(u)\notin\mathcal H$.
\item If $v$ has two premise nodes $u_1,u_2$ ordered so that
$|T_{u_1}|\ge|T_{u_2}|\ge 1$, then $|T_v|=1+|T_{u_1}|+|T_{u_2}|>2|T_{u_2}|$, so
$|T_{u_2}|\le\lfloor|T_v|/2\rfloor$ and $|T_v|\ge 3$. If $L(u_1)=L(v)$ or
$L(u_2)=L(v)$, recurse directly on that child; if $L(u_1)=L(u_2)$, treat $v$ as
having the single premise $u_1$. Otherwise run $\mathrm{Eval}(u_1,\mathcal H)$
to reach $\mathcal H_1=\mathcal H\cup\{L(u_1)\}$ (peak at most
$|\mathcal H|+\lfloor\log_2|T_{u_1}|\rfloor+2\le|\mathcal H|+\lfloor\log_2|T_v|\rfloor+2$),
then run $\mathrm{Eval}(u_2,\mathcal H_1)$ to reach
$\mathcal H_2=\mathcal H\cup\{L(u_1),L(u_2)\}$ (peak at most
$(|\mathcal H|+1)+\lfloor\log_2\lfloor|T_v|/2\rfloor\rfloor+2=|\mathcal H|+\lfloor\log_2|T_v|\rfloor+2$),
infer $L(v)$ from $L(u_1)$ and $L(u_2)$ (active size at most
$|\mathcal H|+3\le|\mathcal H|+\lfloor\log_2|T_v|\rfloor+2$ since $|T_v|\ge 3$),
and delete $\{L(u_1),L(u_2)\}\setminus\mathcal H$.
\end{itemize}
Running $\mathrm{Eval}(v_{\mathrm{root}},\emptyset)$ derives $\{\bot\}$ in at
most $S$ additions and at most $S$ deletions with peak configuration size at
most $\lfloor\log_2 S\rfloor+2$.
\end{proof}

\subsection{Bundled state bits and dynamic programming}

\begin{proof}[Proof of Theorem~\ref{thm:main-stream}]
Put $A=1+d_0(w-1)$, so that $\varepsilon_0=1/(2A)$ and $B=8Akbs_{\mathrm{cfg}}$.
We have $s_{\mathrm{cfg}}\ge 1$ because $\bot\in\mathcal L_S$. If $n<B$,
complete binary branching on $V$ refutes $F$ by at most $2^{n+1}\le 2^{B+1}$
RUP additions of width at most $n$. Assume $n\ge B$ and cut $x_1,\dots,x_n$
into $N=\lceil n/B\rceil\le 2n/B$ consecutive blocks $B_1,\dots,B_N$ of at most
$B$ variables; write $B_{\le m}=B_1\cup\dots\cup B_m$. Then
\begin{equation}\label{eq:stream-budget}
  s_{\mathrm{cfg}}kbN\le\frac{2s_{\mathrm{cfg}}kbn}{B}=\frac{\varepsilon_0 n}{2}
  \le \varepsilon_0 n-2,
\end{equation}
where the last step uses $n\ge B\ge 8A=4/\varepsilon_0$. We construct a
width-$W$ $\mathrm{DER}$ refutation of $F$ with at most $S(2N+1)2^{2W+3}$ steps
and at most $s_{\mathrm{cfg}}kbN$ live extension variables; since $N\le n$,
Theorem~\ref{thm:main-skolem}(1) then gives the claimed $\mathrm{DBC}^-$
refutation.

\paragraph*{Private state bits.}
For $\vec z=(z_0,\dots,z_{b-1})$ let $\mathrm{val}(\vec z)=\sum_d 2^d z_d$.
Each active line $L$ owns private extension variables $z^L_{j,m,d}$
($j\le r_L$, $1\le m\le N$, $d<b$); put $Z^{(j)}_m(L)=(z^L_{j,m,d})_{d<b}$ and
$Z_m(L)=\bigcup_j Z^{(j)}_m(L)$. For $\alpha\in\{0,1\}^V$ let $\hat\alpha$
extend $\alpha$ by the intended values: $\mathrm{val}(\hat\alpha(Z^{(j)}_m(L)))$
is the state of component $j$ after reading $B_{\le m}$. The gate of
$z^L_{j,m,d}$ outputs bit $d$ of the state reached from
$\mathrm{val}(Z^{(j)}_{m-1}(L))$ (from $\iota_{L,j}$ for $m=1$) by reading the
variables of $B_m$; its gate block consists of the blockers of the assignments
to $z^L_{j,m,d}$ and its at most $b+B$ inputs that violate the gate, a
conservative extension of width at most $b+B+1\le W$. Let $\mathcal G(L)$ be
the union of these $r_L Nb$ gate blocks and $\mathcal C_{\mathrm{ass}}(L)$ the
set of blockers of the assignments $\gamma$ of $Z_N(L)$ whose final states
$(\mathrm{val}(\gamma(Z^{(j)}_N(L))))_j$ are rejected by $L$. Then $\hat\alpha$
satisfies $\mathcal G(L)$, and it satisfies $\mathcal C_{\mathrm{ass}}(L)$ if
and only if $\alpha\models L$. For $L=\bot$ we have
$\mathcal G(\bot)=\emptyset$ and $\mathcal C_{\mathrm{ass}}(\bot)=\{\bot\}$.
After every step $t$ the database will be
\begin{equation}\label{eq:stream-inv}
  \Gamma_t=F\cup\bigcup_{L\in\mathcal L_t}\bigl(\mathcal G(L)\cup\mathcal C_{\mathrm{ass}}(L)\bigr).
\end{equation}
During step $t$ all extension variables belong to lines of
$\mathcal L_t\cup\mathcal L_{t+1}$, which is $\mathcal L_{t+1}$ or
$\mathcal L_t$, so at most $s_{\mathrm{cfg}}kbN$ of them are live. Finally
$\bot\in\mathcal C_{\mathrm{ass}}(\bot)\subseteq\Gamma_S$.

\paragraph*{The sweep.}
Let $\mathcal L'$ be a set of lines whose gate blocks are in the database and
$V_0\subseteq V$. The state after block $m$ is
$Y_m=\bigcup_{L\in\mathcal L'}Z_m(L)\cup(V_0\cap B_{\le m})$, and
$\mathrm{CN}_m$ is the set of blockers of the assignments of $Y_m$ that are not
restrictions of any $\hat\alpha$; thus $\mathrm{CN}_0=\emptyset$. Let $\beta$
satisfy $\mathrm{CN}_{m-1}$ and the gate blocks of block $m$ of the lines of
$\mathcal L'$. Then $\beta$ agrees on $Y_{m-1}$ with some $\hat\alpha$, and
changing $\alpha$ on $B_m$ to the values of $\beta$ preserves $\hat\alpha$ on
$Y_{m-1}$, because the states after $B_{\le m-1}$ do not read $B_m$, and makes
it agree with $\beta$ on $Y_m$, by the gates. Hence $\mathrm{CN}_{m-1}$ and
these gate blocks entail $\mathrm{CN}_m$ over $Y_{m-1}\cup B_m\cup Y_m$, a set
of at most $2|\mathcal L'|kb+|V_0|+B$ variables. If this is at most $W$,
complete binary branching by resolution and weakening derives the at most $2^W$
clauses of $\mathrm{CN}_m$ with at most $2^{W+1}$ steps each, after which every
clause outside the database before the sweep and $\mathrm{CN}_m$ is deleted. A
sweep from $\mathrm{CN}_0$ to $\mathrm{CN}_N$ takes at most $N2^{2W+3}$ steps.

\paragraph*{Simulating the steps.}
A step that adds an active line is skipped. A step that adds a new line $L$
first installs $\mathcal G(L)$ by $r_L Nb$ extension steps, block by block. For
an input axiom justified by $F_L$, sweep with $\mathcal L'=\{L\}$ and
$V_0=\vars(F_L)$, over at most $2kb+w_0+B\le W$ variables; for an inference
from $L_1,L_2\in\mathcal L_t$, sweep with $\mathcal L'=\{L_1,L_2,L\}$ and
$V_0=\emptyset$, over at most $6kb+B\le W$ variables. An assignment of $Y_N$
that satisfies $\mathrm{CN}_N$ and $F_L$ (respectively
$\mathcal C_{\mathrm{ass}}(L_1)\cup\mathcal C_{\mathrm{ass}}(L_2)$) is the
restriction of some $\hat\alpha$ with $\alpha\models F_L$ (respectively
$\alpha\models L_1\wedge L_2$), so $\alpha\models L$ and the assignment
satisfies $\mathcal C_{\mathrm{ass}}(L)$. Hence branching over $Y_N$, of size
at most $W$, derives $\mathcal C_{\mathrm{ass}}(L)$, and the clauses outside
$\Gamma_{t+1}$ are deleted. A line deletion deletes
$\mathcal G(L)\cup\mathcal C_{\mathrm{ass}}(L)$. Each step of $\Pi$ costs at
most $(2N+1)2^{2W+3}$ $\mathrm{DER}$ steps, and~\eqref{eq:stream-inv} holds
throughout. Given the transition tables of the lines, the realizable
assignments of $Y_m$ are computed from those of $Y_{m-1}$ by enumerating the
assignments of $B_m$, so the translation runs in time
$\mathrm{poly}(|F|+|\Pi|)\cdot 2^{O(W)}$.
\end{proof}

\begin{proof}[Proof of Corollaries~\ref{cor:stream-instances} and~\ref{cor:tree-stream}]
Corollary~\ref{cor:stream-instances} follows from the encodings after
Definition~\ref{def:res-modp}. Corollary~\ref{cor:tree-stream}(1) is the case
$s_{\mathrm{cfg}}=O(\log n)$. For part~(2), Lemma~\ref{lem:tree-pebble} turns
an $S$-node tree-like refutation into one with at most $2S$ steps and
$s_{\mathrm{cfg}}\le\lfloor\log_2 S\rfloor+2$, so that $2^{O(W)}$ is polynomial
in $S$.
\end{proof}

\begin{corollary}[Inconsistent local linear systems]\label{cor:linsys}
Fix integers $w\ge 2$ and $p\ge 2$.
\begin{enumerate}
\item Fix also $c_1>0$. Let $F$ be a $w$-CNF with at most $c_1 n$ clauses on
$n$ variables, and let $E_1,\dots,E_t$ be linear equations modulo $p$ in these
variables, each implied by clauses of $F$ on at most $w$ variables. If the
equations have no common solution in $\mathbb Z_p^n$, then $F$ has a
$\mathrm{DBC}^-$ refutation of width $O_{w,p,c_1}(1)$ with
$O_{w,p,c_1}(n^2)$ steps.
\item Let $F$ consist, for $m$ equations
$E_j:\sum_{i\in S_j}a_{j,i}x_i\equiv c_j\pmod p$ with $|S_j|\le w$ on $n$
variables, of the blockers of the assignments of $S_j$ violating $E_j$. If the
equations have no common solution in $\mathbb Z_p^n$, then $F$ has a
$\mathrm{DBC}^-$ refutation of width $O_{w,p}(1)$ with $|F|+O_{w,p}(n^2)$
steps.
\item The same holds for the even colouring formula $\mathrm{EC}(G)$ of
Markstr{\"o}m~\cite{mar06}, for every graph $G$ of maximum degree at most $w$
whose degrees are even and whose number of edges is odd.
\item The same holds for the perfect matching formula $\mathrm{PM}(H)$ of a
hypergraph $H$ in which every vertex lies in at most $w$ edges, which says that
exactly one edge at every vertex is chosen, if every edge has exactly $p$
vertices and $p$ does not divide $|V(H)|$, or if $H$ is a bipartite graph whose
two sides have different sizes modulo $p$.
\end{enumerate}
For $p=2$, part~(2) is~\cite[Theorem~4.1]{chi-xor}, proved there by freeing
variables directly, and Buss and Thapen~\cite{bt} gave polynomial
$\mathrm{DSPR}^-$ refutations of even colouring formulas by weakening them to
Tseitin formulas; the new points are general moduli, equations that are only
implied locally, and the uniform bounds. Part~(4) contains the parity principle
on graphs of bounded degree ($p=2$) and the mutilated chessboards ($p=3$), for
which short $\mathrm{PR}^-$ proofs were found in~\cite{hkb19}.
\end{corollary}

\begin{proof}
(1) Write $E_j:\sum_i a_{j,i}x_i\equiv c_j$. The rows
$(a_j,c_j)\in\mathbb Z_p^{n+1}$ generate a subgroup containing $(0,\dots,0,c)$
with $c\not\equiv 0$: the vector of right-hand sides lies outside the image of
the coefficient matrix, so some character $z\mapsto y\cdot z$ of $\mathbb Z_p^t$
vanishes on that image but not on it, and
$\sum_j y_j(a_j,c_j)=(0,\dots,0,y\cdot c)$. Scan the rows and keep a row unless
it lies in the subgroup generated by the rows kept so far. The kept rows $J$
generate the same subgroup, and each of them at least doubles the order of the
subgroup generated before it, so $|J|\le(n+1)\log_2 p$. Write
$(0,\dots,0,c)=\sum_{j\in J}y_j(a_j,c_j)$. A $\mathrm{Res}(\mathrm{MOD}_p)_1$
refutation with $w$-local axioms adds the equations of $J$ one at a time and
keeps their weighted partial sum, deleting each premise after use, and finally
infers $\bot$ from $0\equiv c$; it has $O(n\log p)$ steps and configuration
space $3$, so Corollary~\ref{cor:stream-instances}(1) gives the claim.

(2) Select $J$ as in~(1) and delete the clauses of the other equations in one
batch. The remaining CNF has at most $2^w(n+1)\log_2 p$ clauses, and~(1)
applies to it.

(3) Each vertex constraint of $G$ implies $\sum_{e\ni v}x_e\equiv\deg(v)/2\pmod 2$.
The sum of these equations is $0\equiv |E(G)|\equiv 1$. The formula has at most
$2^w|E(G)|$ clauses on $|E(G)|$ variables, so~(1) applies.

(4) The clauses at a vertex $v$ imply $\sum_{e\ni v}x_e\equiv 1\pmod p$. If
every edge has $p$ vertices, the sum of these equations is $0\equiv |V(H)|$. If
$H$ is a bipartite graph with sides $L$ and $R$, the sum with weights $1$ on
$L$ and $-1$ on $R$ is $0\equiv |L|-|R|$. A vertex in no edge gives the empty
clause, so we may assume $|V(H)|\le p|E(H)|$; the formula then has
$O_{w,p}(|E(H)|)$ clauses on $|E(H)|$ variables, and~(1) applies.
\end{proof}

\begin{corollary}[Sums of local inequalities]\label{cor:sums-ineq}
Fix $w\ge 2$ and $c_1>0$. Let $F$ be a $w$-CNF with $m\le c_1 n$ clauses on $n$
variables, and let $L_1,\dots,L_t$ be cutting-planes lines, each implied by
clauses of $F$ on at most $w_0$ variables, such that under every assignment
their left-hand sides add up to less than $D=\sum_i\deg(L_i)$. Then $F$ has a
$\mathrm{DBC}^-$ refutation with $(t+1)\,n\,2^{O_{w,c_1}(w_0+\log D)}$ steps.

In particular, let $G$ be a bipartite graph with $n$ edges and with more
pigeons than holes, in which every pigeon has degree at most $d$ and every hole
has degree at most $w_0$, and let the graph pigeonhole formula
$\mathrm{PHP}(G)$~\cite{bsw01}, which has a variable for every edge and says
that every pigeon uses one of its edges and that no two edges at a hole are
used, have at most $c_1 n$ clauses. Then $\mathrm{PHP}(G)$ has a
$\mathrm{DBC}^-$ refutation with $2^{O_{d,c_1}(w_0+\log n)}$ steps. This is
$n^{O_d(1)}$ for graphs of maximum degree $d$, and it is polynomial whenever
the hole degrees are $O(\log n)$ and their squares add up to $O(n)$.
\end{corollary}

\begin{proof}
A cutting-planes refutation adds the lines one at a time to a running sum,
deleting each premise after use, and infers $0\ge 1$ from the total, which no
assignment satisfies. It has $O(t)$ steps, configuration space $3$ and degrees
at most $D$, so Corollary~\ref{cor:stream-instances}(2) with
$b=\lceil\log_2(D+1)\rceil$ and $w_0$-local axioms gives the bound.

For $\mathrm{PHP}(G)$, the clause at a pigeon $u$ implies $\sum_{e\ni u}x_e\ge 1$,
and the clauses at a hole $h$ imply $\sum_{e\ni h}\neg x_e\ge\deg(h)-1$. Under
every assignment the left-hand sides of these lines add up to $n$, while their
degrees add up to at least $n$ plus the number of pigeons minus the number of
holes, and to at most $2n$. A pigeon without edges gives the empty clause and
holes without edges may be dropped, so $t\le 2n$. For maximum degree $d$ the
formula has at most $(d+1)n/2$ clauses.
\end{proof}

The hypotheses on the hole degrees hold with high probability for random
bipartite graphs in which every pigeon chooses $d$ holes among linearly many;
on such graphs $\mathrm{PHP}(G)$ requires resolution refutations of exponential
size~\cite{bsw01}. The same argument applies to other counting principles given
by local cardinality constraints, such as the subset cardinality formulas
of~\cite{mn14} on matrices with a bounded number of ones in every row and
column.

\begin{remark}[Fixed order]\label{rem:fixed-order}
All lines of a streaming refutation share one variable order, because the
private state bits are bundled along one block structure. Ordered decision
diagrams with a reordering rule are exponentially stronger than with a fixed
order~\cite{biks18}, and Theorem~\ref{thm:main-stream} says nothing about them.
\end{remark}

\begin{remark}[Beyond logarithmic $kb\cdot s_{\mathrm{cfg}}$]\label{rem:beyond-log}
The exponent in Theorem~\ref{thm:main-stream} is linear in
$kbs_{\mathrm{cfg}}$, so the simulation is polynomial whenever
$kb\cdot s_{\mathrm{cfg}}=O(\log(S+n))$, even for slowly growing $k$ or $b$;
for cutting planes of polynomial degree this requires constant configuration
space. A DAG $\mathrm{Res}(\oplus)$ refutation~\cite{is20} may instead keep
$\Theta(n)$ lines active or use lines with $\Theta(n)$ equations. The
construction then needs blocks of size $\omega(\log n)$ under the linear pool
budget and is no longer polynomial.
\end{remark}

\subsection{Unrestricted hole degrees and banded polynomials}
\label{subsec:v10-streaming}

In Corollary~\ref{cor:sums-ineq} a hole of large degree breaks the bounds
twice: its binary clauses violate $m\le c_1n$, and its inequality, loaded as an
axiom, mentions too many variables. Theorem~\ref{thm:local-pool-skolem} removes
the first obstacle and the next lemma the second: cutting planes derives the
inequality of a hole from the binary hole clauses in constant configuration
space.

\begin{lemma}[At most one, in constant space]\label{lem:amo}
Let $\emptyset\ne S\subseteq V$, and suppose that $F$ contains
$\neg x\vee\neg y$ for all distinct $x,y\in S$. Let $w_0\ge2$ and $3|V|+1<2^b$. For every line $R$, a
cutting-planes derivation from $F$ with lines of degree below $2^b$ and axioms
on at most $w_0$ variables leads from the configuration $\{R\}$ to
$\{R,\ \sum_{x\in S}\neg x\ge|S|-1\}$ in at most $6(|S|+1)^2$ steps, through
configurations of at most four lines.
\end{lemma}

\begin{proof}
For $\emptyset\ne S'\subseteq S$ write $A_{S'}$ for the line
$\sum_{v\in S'}\neg v\ge|S'|-1$, which says that at most one variable of $S'$
is true. Start with the trivial axiom $A_{\{x_1\}}$ for some $x_1\in S$, and
add the other variables of $S$ one at a time. Let $\{R,A_{S'}\}$ be active
and $x\in S\setminus S'$. For $T\subseteq S'$ let $N_T$ be the line
\[
  3\sum_{v\in T}\neg v+2\sum_{v\in S'\setminus T}\neg v+\neg x
  \ \ge\ 3|T|+2|S'\setminus T|-2,
\]
which says $3\sum_{v\in T}v+2\sum_{v\in S'\setminus T}v+x\le3$. The line
$N_\emptyset$ follows from $A_{S'}$. For $y\in S'\setminus T$ the line
$N_{T\cup\{y\}}$ follows from $N_T$ and the axiom $\neg x+\neg y\ge1$: if $y$
is true, then $x$ is false and $N_T$ makes the other variables of $S'$ false.
Finally $A_{S'\cup\{x\}}$ follows from $N_{S'}$ and $A_{S'}$: if $x$ is true,
$N_{S'}$ makes all of $S'$ false. Each new line replaces its predecessor and
each axiom is deleted after use, so at most four lines are active, and all
degrees are at most $3|V|+1$. The variable $x$ costs at most $6(|S'|+1)$
steps, so there are at most $6(|S|+1)^2$ steps in total.
\end{proof}

\begin{theorem}[Graph pigeonhole principle with unrestricted hole degrees]\label{thm:all-gphp}
Fix $d\ge1$. Let $G$ be a bipartite graph with a set $P$ of pigeons, a set $H$
of holes, $|P|>|H|$, and $n$ edges, in which every pigeon has at most $d$
edges, and let $3n+|P|+1<2^b$. Let $F$ be a CNF over the edge variables that
contains $\mathrm{PHP}(G)$ and each of whose clauses mentions only edges of a
single pigeon or only edges of a single hole. Then $F$ has a $\mathrm{DBC}^-$
refutation that deletes input clauses only in one initial batch, with at most
\[
  |F|+2^{B+1}+\tfrac14n(4d+1)^2+3
  +\bigl(2+(6(n+1)^2+5)(|P|+|H|)\bigr)(2n+1)\,2^{2W+3}\,2^{(W+1)(s_0+1)+2}
\]
steps, where $B=64bd$, $W=\max\{6b,2b+\max\{d,2\}\}+B$ and $s_0=4d+1$. If
some pigeon has no edge, then $\bot\in F$; otherwise $|H|<|P|\le n$, and for
fixed $d$ and the least such $b$ the bound is $|F|+n^{O(d^2)}$.
\end{theorem}

\begin{proof}
For $Q\subseteq P$ let $N(Q)$ be the set of holes adjacent to $Q$. As
$|N(P)|<|P|$, there is a minimal $Q\subseteq P$ with $|N(Q)|<|Q|$, and then
$|Q|=|N(Q)|+1$. If $N(Q)=\emptyset$, then $Q$ is a pigeon without edges and
$\bot\in F$. Otherwise let $E_Q$ be the set of the $n_Q\le d|Q|\le2d|N(Q)|$
edges at $Q$, and $F_Q\subseteq\mathrm{PHP}(G)$ the graph pigeonhole formula of
$Q$, $N(Q)$ and $E_Q$.

\emph{The pool.} Fix $p\in Q$. By the minimality of $Q$, every subset of
$Q\setminus\{p\}$ satisfies Hall's condition, so $Q\setminus\{p\}$ has a
matching into $N(Q)$, which covers $N(Q)$ because both have $|N(Q)|$ elements.
Call a hole of $N(Q)$ light if it has at most $4d$ edges in $E_Q$; as
$n_Q\le2d|N(Q)|$, at least half of the holes are light. Let $U$ be the set of
the matching edges at light holes. Then $|N(Q)|\le2|U|$, hence
$n_Q\le4d|U|$. An edge $u\in U$ occurs in at most $4d$ clauses of $F_Q$: its
pigeon clause, of width at most $d$, and the binary clauses of its hole, which
are the clauses containing $\neg u$. No clause of $F$ contains two edges
$u\ne u'$ of $U$, since they have different pigeons and different holes.

\emph{Cutting planes.} Keep a running sum $R$, initially $0\ge0$. For each
pigeon $p\in Q$ add the axiom $\sum_{e\in E(p)}e\ge1$ on at most $d$ variables
to $R$, and for each hole $h\in N(Q)$ derive
$\sum_{e\in E_Q(h)}\neg e\ge|E_Q(h)|-1$ by Lemma~\ref{lem:amo} and add it to
$R$. Every edge of $E_Q$ has its pigeon in $Q$ and its hole in $N(Q)$, so the
final sum reads $\sum_{e\in E_Q}(e+\neg e)\ge|Q|+n_Q-|N(Q)|=n_Q+1$, a
contradiction. This refutation of $F_Q$ has degrees below $2^b$, axioms on at
most $\max\{d,2\}$ variables, configuration space~$4$ and at most
$2+(6(n_Q+1)^2+5)(|Q|+|N(Q)|)$ steps.

\emph{Translation.} If $|U|\ge4$, apply
Theorem~\ref{thm:local-pool-skolem}(2), with Corollary~\ref{cor:stream-instances}(2),
to $F_Q\subseteq F$ with $k=1$, $s_{\mathrm{cfg}}=4$, $d_0=4d+1$,
$w_{\mathrm{loc}}=\max\{d,2\}$ and $w_N=2$; it applies because
$16bn_Q\le B|U|$. If $|U|\le3$, then $n_Q\le12d\le B$, and complete branching
on $E_Q$ refutes $F$ in at most $2^{B+1}$ steps.
\end{proof}

In particular the bound holds for the functional and onto variants of
$\mathrm{PHP}(G)$, which add the clauses $\neg e\vee\neg e'$ for edges $e\ne
e'$ of one pigeon and $\bigvee_{e\in E(h)}e$ for each hole $h$.

Next, sliding-window state bits extend Corollary~\ref{cor:stream-instances}(1)--(2)
from linear forms to nonlinear polynomials of bounded index span.

\begin{corollary}[Banded nonlinear streaming systems]\label{cor:banded-poly}
Fix an order $x_1,\dots,x_n$ of $V$ and an integer $\beta\ge 0$. Call a
monomial $\prod_{\ell\in I}\ell$ over $\mathrm{Lits}(V)$ \emph{$\beta$-banded}
if $|I|\le 1$ or $\max\{i:\mathrm{var}(\ell)=x_i,\ \ell\in I\}-\min\{i:\mathrm{var}(\ell)=x_i,\ \ell\in I\}\le\beta$.
\begin{enumerate}
\item A disjunction of a clause $C$ and at most $k$ polynomial equations modulo
$p\ge 2$ whose monomials are $\beta$-banded is a streaming line with $k+1$
components ($k$ without $C$) and $b=\beta+\lceil\log_2 p\rceil$ state bits.
\item A polynomial inequality $\sum_I a_I\prod_{\ell\in I}\ell\ge c$ with
natural coefficients $a_I$, degree $c\ge 1$, and $\beta$-banded monomials is a
streaming line with $k=1$ component and $b=\beta+\lceil\log_2(c+1)\rceil$ state
bits.
\end{enumerate}
Consequently Theorem~\ref{thm:main-stream}, Corollary~\ref{cor:tree-stream} and
Theorem~\ref{thm:local-pool-skolem}(2) apply with these values of $b$ and $k$.
\end{corollary}

\begin{proof}
At step $i$, component $j$ stores in $\beta$ bits the window
$(\alpha(x_{\max\{1,i-\beta+1\}}),\dots,\alpha(x_i))$ (padded with $0$ for
$i<\beta$; the transition $\delta_{L,j}(x_i,\cdot,\cdot)$ depends on $x_i$ and
hence knows $i$) together with the partial sum modulo $p$ (respectively the sum
capped at $c$) of all terms whose rightmost variable has index at most $i$.
Upon reading $\alpha(x_{i+1})$, every $\beta$-banded monomial whose rightmost
variable is $x_{i+1}$ depends only on $x_{i+1}$ and variables in that stored
$\beta$-bit window, so the partial sum updates deterministically.
\end{proof}

The clique--colouring formula $\mathrm{CC}_{M,k}$ says that a graph on $M$
vertices contains a $k$-clique and is $(k-1)$-colourable. Its variables are
$e_{u,v}$ ($1\le u<v\le M$), $q_{i,u}$ ($i\le k$, $u\le M$) and $c_{u,j}$
($u\le M$, $j\le k-1$), and its clauses are $\bigvee_{u}q_{i,u}$,
$\neg q_{i,u}\vee\neg q_{i',u}$ ($i<i'$), $\neg q_{i,u}\vee\neg q_{i',v}\vee
e_{u,v}$ ($i\ne i'$, $u<v$), $\bigvee_j c_{u,j}$ and
$\neg c_{u,j}\vee\neg c_{v,j}\vee\neg e_{u,v}$ ($u<v$). For suitable $k$,
every cutting-planes refutation of $\mathrm{CC}_{M,k}$ has exponential
size~\cite{pud97}. Buss and Thapen gave polynomial-size $\mathrm{SPR}^-$
refutations~\cite[Theorem~4.7]{bt}; the published proof contains a mistake,
and a corrected proof is given in~\cite{btcorr}. With
Theorem~\ref{thm:main-collapse} this yields polynomial-size $\mathrm{DBC}^-$
refutations. We give a direct one, which is formally verified.

\begin{proposition}[Clique--colouring]\label{prop:clique-coloring}
For $2\le k\le M/3$, the formula $\mathrm{CC}_{M,k}$ has a $\mathrm{DBC}^-$
refutation with at most $60k^3M^2$ steps, and every CNF
$F\supseteq\mathrm{CC}_{M,k}$ has one with at most
$|F\setminus\mathrm{CC}_{M,k}|$ more steps. Consequently, cutting planes does
not polynomially simulate the systems of Theorem~\ref{thm:main-collapse}.
\end{proposition}

\begin{proof}
For $F\supseteq\mathrm{CC}_{M,k}$, first delete the other clauses.
\emph{Freeing the edge names.} No clause contains two edge variables. Add by
RUP all resolvents $\neg q_{i,u}\vee\neg q_{i',v}\vee\neg c_{u,j}\vee\neg
c_{v,j}$ on edge variables, for $i\ne i'$, $u\ne v$ and $j\le k-1$, and delete
all clauses containing an edge variable. The $\binom M2$ edge variables are now
free. As $M\ge 3k$, we have $k(k-1)+kM\le\binom M2$, so we may fix distinct
edge variables $p_{i,j}$ ($i\le k$, $j\le k-1$) and $a_{i,u}$ ($i\le k$,
$u\le M$).

\emph{One colour at a time.} For $j=1,\dots,k-1$ in turn, add by BC on
$a_{i,u}$ the three clauses of $a_{i,u}\leftrightarrow q_{i,u}\wedge c_{u,j}$
and by BC on $p_{i,j}$ the $M+1$ clauses of $p_{i,j}\leftrightarrow\bigvee_u
a_{i,u}$, for all $i$ and $u$. Then add by RUP the clauses $\neg
q_{i,u}\vee\neg c_{u,j}\vee p_{i,j}$ and, for every pair $i<i'$, first $\neg
a_{i,u}\vee\neg a_{i',v}$ for all $u,v$ (unit propagation sets $q_{i,u}$,
$c_{u,j}$, $q_{i',v}$, $c_{v,j}$ and falsifies $\neg q_{i,u}\vee\neg
q_{i',u}$ if $u=v$ and one of the resolvents otherwise), then $\neg
a_{i,u}\vee\neg p_{i',j}$ for all $u$, and then $\neg p_{i,j}\vee\neg
p_{i',j}$. Finally delete all clauses containing some $a_{i,u}$, which frees
these names for the next colour.

\emph{The pigeonhole principle.} For each $i$, add by RUP the clauses $\neg
q_{i,u}\vee\bigvee_j p_{i,j}$ ($u\le M$), using $\bigvee_j c_{u,j}$, and then
$\bigvee_j p_{i,j}$, using $\bigvee_u q_{i,u}$. Deleting all clauses except
these $k$ clauses and the clauses $\neg p_{i,j}\vee\neg p_{i',j}$ leaves
$\mathrm{PHP}^k_{k-1}$ on the variables $p_{i,j}$. Example~\ref{ex:cook}
refutes it in $\mathrm{DBC}^-$ without other variables; we rename that
refutation.

The first stage has $O(k^3M^2)$ steps, each colour $O(k^2M^2)$, the third
stage $O(k^3M^2)$ and the last $O(k^4)$; the formal proof gives the bound
$60k^3M^2$. Taking $k$ as in~\cite{pud97} gives the last claim.
\end{proof}

We collect the extensions of this and the previous appendix.

\begin{theorem}[Local pools and further instances]\label{thm:v10-extensions}
The simulations extend as follows.
\begin{enumerate}
\item \emph{Inputs of any density and width with a local pool.} Let $F$ be an
unsatisfiable CNF on $V$, and let $U\subseteq V$, $|U|\ge2$, be a set of
variables no two of which occur in a common clause, each occurring in at most
$d_0$ clauses of width at most $w_{\mathrm{loc}}$; the other clauses may have
any width and number. Put $s_0=\max\{1,d_0(w_{\mathrm{loc}}-1)\}$. Every
$S$-step width-$W$ $\mathrm{DER}$ refutation of $F$ with at most $|U|-2$ live
extension variables translates into a $\mathrm{DBC}^-$ refutation of $F$ with at
most $\tfrac14|U|d_0^2+|F|+3+S\cdot 2^{(W+1)(s_0+1)+2}$ steps and one initial
batch of input deletions; Theorem~\ref{thm:main-stream} holds with $U$ in
place of the set of Lemma~\ref{lem:low-deg-indep} and blocks of any size $B$
with $4kbs_{\mathrm{cfg}}n\le B|U|$, if $|U|\ge4$
(Theorem~\ref{thm:local-pool-skolem}). Under the conditions of
Theorem~\ref{thm:local-pool-skolem}(3) the same holds for Frege refutations; on
sparse $w$-CNFs this simulates every $S$-size tree-like Frege refutation whose
lines have $O_{w,c_1,\mathcal F}(n/\log S)$ non-atomic subformulas
(Corollary~\ref{cor:tree-frege}).
\item \emph{Graph pigeonhole principle with arbitrary hole degrees.} Fix
$d\ge1$. For every bipartite graph $G$ with more pigeons than holes in which
every pigeon has degree at most $d$, with no bound on the hole degrees, the
formula $\mathrm{PHP}(G)$, and every CNF $F$ that contains it and whose other
clauses each mention the edges of a single pigeon or of a single hole, has a
$\mathrm{DBC}^-$ refutation with $|F|+|E(G)|^{O(d^2)}$ steps and one initial
batch of input deletions (Theorem~\ref{thm:all-gphp}). Its proof derives the
inequality of each hole from the binary hole clauses by cutting planes in
constant configuration space (Lemma~\ref{lem:amo}).
\item \emph{Banded nonlinear streaming.} Modulo-$p$ polynomial equations and
degree-$c$ polynomial inequalities over $x_1,\dots,x_n$ whose monomials have
index span at most $\beta$ are streaming lines with
$b=\beta+\lceil\log_2 p\rceil$ and $b=\beta+\lceil\log_2(c+1)\rceil$ state bits
(Corollary~\ref{cor:banded-poly}).
\end{enumerate}
\end{theorem}

\begin{proof}[Proof of Theorem~\ref{thm:v10-extensions}]
Combine Theorem~\ref{thm:local-pool-skolem}, Corollary~\ref{cor:tree-frege},
Theorem~\ref{thm:all-gphp} and Corollary~\ref{cor:banded-poly}.
\end{proof}

% ==============================================================================
\section{Details of the formal verification}\label{app:lean}
\sloppy

\paragraph*{Trusted definitions.}
A reader must check that the definitions match Sections~\ref{sec:prelim},
\ref{sec:skolem} and~\ref{sec:streaming}; everything else is checked by Lean.
Literals are pairs of a variable and a sign, clauses and databases are finite
sets. Unit propagation is defined twice, as the inductive closure of the unit
rule and as the operational procedure on $\Gamma|_{\alpha_C}$, and the two are
proved equivalent, so that $\Gamma\vdash_1 C$ is exactly the paper's notion.
Substitutions are arbitrary maps from variables to $\{0,1\}\cup\mathrm{Lits}$,
which covers every finite partial map. The six rules, the $\mathrm{WSR}$ steps
of~\cite{rp23}, set-blocked clauses, the deletion systems with budget $e$, the
clause space of a derivation and the rules of $\mathrm{DER}$ are defined as in
the text; the extension rule of $\mathrm{DER}$ is stated semantically, as
conservativity in the new variable. Frege systems are given by finitely many
connectives and rule schemata with substitution instances. Streaming lines are
given by their numbers of components, start states, transition functions and
acceptance conditions along a duplicate-free list of the variables,
$\mathrm{Res}(\mathrm{MOD}_p)_k$ by lists of equations with natural coefficients
read modulo $p$, and cutting planes by natural coefficients on literals and a
degree, ordered decision diagrams level by level with nodes numbered below
$2^b$; their refutations have the three kinds of steps of
Definition~\ref{def:streaming}. A linear equation is encoded by the blockers of
the assignments of its support that violate it, and a system is inconsistent if
a combination with natural coefficients reads $0\equiv c\not\equiv 0\pmod p$; a
graph is given by the incidence sets of its vertices, $\mathrm{EC}(G)$ by the
blockers of the assignments of each incidence set that do not set exactly half
of it to $1$, and the perfect matching and graph pigeonhole formulas by one
positive clause and the binary clauses of each incidence set. A tree-like
refutation is a proof tree whose leaves are input axioms and whose inner nodes
are unary or binary semantic inferences.

\paragraph*{Formal statements.}
Lean proves Theorem~\ref{thm:step-sim} with its constants
(\texttt{step\_sim}, \texttt{step\_sim\_fresh}, \texttt{step\_sim\_lit},
\texttt{step\_sim\_size}), Lemma~\ref{lem:basic-props},
including the normalization~(5) (\texttt{guardedSR\_norm}),
Lemma~\ref{lem:rat-in-dbc} (\texttt{rat\_reach\_fine}),
Lemmas~\ref{lem:subst-res}, \ref{lem:branch-routing}
and~\ref{lem:branch-invert} (\texttt{subst\_resolvent}, \texttt{routing},
\texttt{branch\_invert}), the soundness of the six systems
(\texttt{refutation\_sound}), the agreement of the two definitions of unit
propagation (\texttt{opConflict\_iff}, \texttt{rup\_iff\_restrict}), the three
parts of Theorem~\ref{thm:main-collapse} for all $e$ (\texttt{equivalenceE},
\texttt{equivalenceE\_fresh}, \texttt{equivalenceE\_size}), Remark~\ref{rem:special-witness}
(\texttt{single\_lit\_case}), Proposition~\ref{prop:wsr-sbc}(1) and~(2) with
their system forms (\texttt{sbc\_stdSR}, \texttt{sbc\_to\_sys},
\texttt{sys\_to\_sbc}, \texttt{wsr\_step}, \texttt{wsr\_step\_fresh},
\texttt{wsr\_equivalenceE}, \texttt{wsr\_equivalenceE\_fresh}),
Lemma~\ref{lem:low-deg-indep}, Lemma~\ref{lem:prefix-labels} with the bound
$2s+3d+2$ (\texttt{prefix\_labels}), Lemma~\ref{lem:tree-pebble} for arbitrary
proof trees (\texttt{tree\_pebble}), both statements of
Theorem~\ref{thm:main-skolem}(1) (\texttt{der\_to\_dbc\_linear},
\texttt{der\_to\_drat\_linear}), for every $d_0$, and the soundness of
$\mathrm{DER}$ (\texttt{der\_sound}), Theorem~\ref{thm:main-skolem}(2) for an
arbitrary Frege system (\texttt{frege\_to\_dbc\_general}),
Theorem~\ref{thm:main-stream} for every block size
$B\ge 4kbs_{\mathrm{cfg}}/\varepsilon_0$ (\texttt{stream\_to\_dbc}),
Corollary~\ref{cor:stream-instances}(1) with and without side clauses
(\texttt{modpc\_to\_dbc}, \texttt{modp\_to\_dbc}), (2) (\texttt{cp\_to\_dbc})
and~(3) (\texttt{obdd\_to\_dbc}), Corollary~\ref{cor:tree-stream}(2)
(\texttt{tree\_stream\_to\_dbc}, \texttt{tree\_modp\_to\_dbc}),
Corollary~\ref{cor:linsys}(1) with the subgroup-chain selection
(\texttt{linsys\_local\_select\_to\_dbc}), (2) (\texttt{linsys\_dense\_to\_dbc}),
(3) (\texttt{ec\_to\_dbc}) and~(4) (\texttt{count\_to\_dbc},
\texttt{bip\_pm\_to\_dbc}), Corollary~\ref{cor:sums-ineq} with explicit bounds
(\texttt{cp\_accum\_to\_dbc}, \texttt{gphp\_to\_dbc}),
Theorem~\ref{thm:local-pool-skolem}(1) and~(2) (\texttt{der\_to\_dbc\_pool},
\texttt{stream\_to\_dbc\_pool}, \texttt{cp\_to\_dbc\_pool}),
Lemma~\ref{lem:amo} (\texttt{amo\_build}), Theorem~\ref{thm:all-gphp} and the
cutting-planes refutation in its proof (\texttt{gphp\_all\_to\_dbc\_sup},
\texttt{gphp\_all\_to\_dbc}, \texttt{gphp\_cp\_refutation}), and
Remark~\ref{rem:width-role} (\texttt{orAnd\_cnf\_size}, \texttt{reuse\_pool}),
Theorem~\ref{thm:elim-fresh} (\texttt{elimE\_refute}; for fixed fresh names
\texttt{elim\_refute\_list}), Corollary~\ref{cor:const-budget}
(\texttt{elimE\_zero}, \texttt{collapse\_const}) and
Theorem~\ref{thm:restrict} (\texttt{restrict\_closure}),
Lemma~\ref{lem:learn} (\texttt{learn\_guarded}, \texttt{learn}), and
Theorem~\ref{thm:few-ext} for derivations over $X\cup Z$ blocked on $Z$
(\texttt{er\_learn\_clause}, \texttt{er\_refute}; restriction
\texttt{derives\_restrict}, renaming \texttt{derives\_swaps}, merging
\texttt{learn\_clause}), Theorem~\ref{thm:live-names} (\texttt{er\_learn\_slack},
\texttt{er\_learn\_live}, \texttt{er\_learn\_cover}, \texttt{er\_refute\_slack},
\texttt{er\_learn\_full}; restriction with renaming
\texttt{derives\_restrict\_perm}) and Corollary~\ref{cor:overflow}
(\texttt{er\_refute\_overflow}, greedy cover \texttt{exists\_cover}), and
Example~\ref{ex:cook} (\texttt{cook\_schedule}, \texttt{cook\_php\_dbc}),
Proposition~\ref{prop:clique-coloring} (\texttt{CC.cc\_dbc\_le},
\texttt{CC.cc\_superset}; stages \texttt{CC.stage1}, \texttt{CC.colour},
\texttt{CC.stage3}; renaming \texttt{derives\_perm}), and
Theorem~\ref{thm:ext-no-new} (\texttt{ger\_to\_dbc}, \texttt{dbc\_to\_ger},
\texttt{ger\_names\_refute}; renaming step \texttt{krh\_step}; for the six
systems \texttt{sys\_to\_ger}, \texttt{ger\_to\_sys}), each with the stated
bounds. A refutation with $d_{\mathrm{del}}$ deletion
batches is given by its addition-only stages and the databases between them.
Formalizing Theorems~\ref{thm:main-skolem}(1) and~\ref{thm:main-stream} led to
the proofs of Sections~\ref{sec:skolem} and~\ref{sec:streaming}: no truth-table
clauses, no stored representations of input clauses, two guard variables, a
uniform treatment of $\bot$, the budget $s_{\mathrm{cfg}}kbN$, and lines given
by arbitrary automata. The normalization of witnesses and the proof of
Theorem~\ref{thm:step-sim} with a switch inside $C$ were also found during the
formalization; an earlier formal proof used a switch outside $C$ and two
Davis--Putnam eliminations, with $(|\Gamma|+1)^4$ in place of $(|\Gamma|+1)^2$.
So were the choice of a rare switch in Theorem~\ref{thm:step-sim}(3), the
at-most-one lines of Lemma~\ref{lem:amo}, the matching pool of
Theorem~\ref{thm:all-gphp}, and the observation that only the clauses
containing $\neg v$ enter the Skolem scope in Theorem~\ref{thm:local-pool-skolem},
which improved the exponent in Theorem~\ref{thm:all-gphp} from $O(d^4)$ to
$O(d^2)$.

\paragraph*{Not formalized.}
Lean verifies the existence of the translated proofs and their size, not the
running time of the translation, and the asymptotic readings of the explicit
bounds are left to the reader. Not formalized in Lean are
Theorem~\ref{thm:local-pool-skolem}(3), Corollaries~\ref{cor:tree-frege}
and~\ref{cor:banded-poly}, and Remarks~\ref{rem:proj-limit}
and~\ref{rem:restrictions-er}.

\end{document}